\documentclass{aa}  

\usepackage{graphicx}
\usepackage[varg]{txfonts}
\usepackage{natbib}
\bibpunct{(}{)}{;}{a}{}{,} % to follow the A&A style

\usepackage[colorlinks=true,linkcolor=blue,citecolor=blue,urlcolor=blue]{hyperref}
\usepackage{url}
\usepackage{caption}
\usepackage{booktabs}  
\usepackage{siunitx} % for degree symbol
\usepackage{amsmath} % for splitting equations
\usepackage{breqn}
\usepackage{amssymb}
\usepackage{float} % Required for the H specifier

\usepackage{subcaption}         % necessary for continued figures, example in section 3
\usepackage{lscape}             % to rotate a single page table, example in appendix.
\usepackage{placeins}           % useful with \FloatBarrier, to keep 
\usepackage{orcidlink}

\begin{document}

   \title{VISTA Magellanic Clouds (Deep) observations}

   \subtitle{High-precision astrometry in the centres of the Magellanic Clouds}

      \author{F. Niederhofer\inst{1}\orcidlink{0000-0002-4341-9819}
          \and
          M. Libralato\inst{2}\orcidlink{0000-0001-9673-7397}
          \and 
          M. Griggio\inst{3}\orcidlink{0000-0002-5060-1379}
          \and
          M.-R. L. Cioni\inst{1}\orcidlink{0000-0002-6797-696X}
          \and
          A. Bellini\inst{3}\orcidlink{0000-0003-3858-637X}
          \and
          L. R. Bedin\inst{2}\orcidlink{0000-0003-4080-6466}
          \and
          S. Vijayasree\inst{1,4}\orcidlink{0009-0009-3771-9530}
          \and \\
          R. de Grijs\inst{5,6}\orcidlink{0000-0002-7203-5996}
          \and 
          V. D. Ivanov\inst{7}\orcidlink{0000-0002-5963-1283}
          \and
          J. M. Oliveira\inst{8}\orcidlink{0000-0002-0861-7094}
          \and 
          J. Th. van Loon\inst{8}\orcidlink{0000-0002-1272-3017}
      }

   \institute{Leibniz-Institut für Astrophysik Potsdam, An der Sternwarte 16, D-14482 Potsdam, Germany\\
        \email{fniederhofer@aip.de}
        \and INAF - Osservatorio Astronomico di Padova, Vicolo dell'Osservatorio 5, Padova I-35122, Italy
        \and Space Telescope Science Institute, 3700 San Martin Drive, Baltimore, MD 21218, USA
        \and Institut für Physik und Astronomie, Universität Potsdam, Haus 28, Karl-Liebknecht-Str. 24/25, D-14476 Golm (Potsdam), Germany
        \and School of Mathematical and Physical Sciences, Macquarie University, Balaclava Road, Sydney, NSW 2109, Australia
        \and Astrophysics and Space Technologies Research Centre, Macquarie University, Balaclava Road, Sydney, NSW 2109, Australia
        \and European Southern Observatory, Karl-Schwarzschild-Strasse 2, D-85748 Garching bei München, Germany
        \and Lennard-Jones Laboratories, Keele University, Keele ST5 5BG, United Kingdom
        }

   \date{Received date /
Accepted date}

% \abstract{}{}{}{}{} 
% 5 {} token are mandatory
 
  \abstract{We present high-precision proper motion measurements within the central $\sim$1.5~deg$^2$ regions of the Large and Small Magellanic Clouds (LMC and SMC) using near-infrared ground-based observations from the 4-metre VISTA telescope. To this end, we combined data from the VISTA survey of the Magellanic Cloud system (VMC) with deep observations of the densest parts of the Clouds, taken approximately 10 years later. For this work, we employed an adapted version of a sophisticated routine originally developed for astrometric and photometric measurements of \textit{Hubble} Space Telescope (HST) data. The long time baseline combined with the state-of-the-art reduction techniques allowed us to achieve nominal proper motion precisions for the best measured stars of $\sim$55~$\mu$as\,yr$^{-1}$. Compared to previous studies using the VMC dataset, our new measurements represent a factor of ten overall improvement in precision. To highlight the potential of our dataset, we demonstrate two different science applications. First, we determined the velocity dispersion of stars within the SMC in the plane of the sky and present the first spatially-resolved velocity-dispersion and velocity-dispersion-anisotropy maps of the SMC. The galaxy was found to display a complex structure in its dispersion properties, attesting to its disturbed nature. In the second application, we combined the VMC astrometry with multi-band photometry from HST to determine the bulk motion of the ancient LMC star cluster NGC~1916 (12~Gyr, 6$\times10^5$\,M$_{\sun}$) and reconstructed for the first time its orbit within the LMC. We found that the cluster is confined within the inner regions of the LMC and follows an almost planar, quasi-periodic orbit with an apocentre of $\sim$0.40~kpc and a pericentre of $\sim$0.03~kpc. In upcoming studies, we will combine the astro-photometric catalogues presented in this work with spectroscopic line-of-sight velocity and metallicity measurements from the 4MOST 1001MC survey to investigate the full chemo-dynamic structure of the innermost regions of the Clouds. 
   }


   \maketitle
   \nolinenumbers
%
%-------------------------------------------------------------------

\section{Introduction}\label{sec:intro}

On a dark night, the Southern sky treats an observer with a spectacular view of two nebular objects, the Large and Small Magellanic Clouds (LMC and SMC). It was already suggested by \citet{Abbe1867} that the two Clouds are individual objects composed of stars that reside outside our own Galaxy. Indeed, both Clouds are dwarf-galaxy satellites of the Milky Way, and with distances of $\sim$50~kpc \citep[LMC;][]{Pietrzynski19} and $\sim$62~kpc \citep[SMC;][]{Graczyk20}, they are the closest example of an interacting pair of dwarf galaxies. 
\citet{Kallivayalil06b, Kallivayalil06a}, and later \citet{Kallivayalil13}, employed multi-epoch observations from the \textit{Hubble} Space Telescope (HST) to precisely measure for the first time the bulk proper motions (PMs) of the LMC and SMC. The unexpected fast motions of the two galaxies, in connection with reconstructions of their orbits around the Milky Way, strongly favour a scenario in which the two Clouds are on their first or second orbit around our Galaxy \citep[e.g.,][]{Besla07, Patel17, Vasiliev23, Vasiliev24, Besla26}. 

Numerical simulations of the Clouds further suggest that the two galaxies have already been gravitationally bound to each other for more than 2~Gyr \citep[e.g.,][]{Besla12, Diaz12}. During that time, they experienced several mutual interactions \citep[e.g.,][]{Cullinane22a, Cullinane22b, Navarrete23, Niederhofer26} which left their imprints on their internal structure and dynamics \citep[see, e.g.][]{Besla16, Choi22, Rathore25}. 
The morphology of the LMC disc is characterised by warps \citep[e.g.][]{Choi18, Oden26} and bends that reveal themselves as varying inclination angles of the disc plane as a function of galactocentric radius \citep{Jimenez25b}. While the overall velocity structure of the disc is typical for a spiral galaxy and can be described by a simple rotating model, the residual velocity maps show considerable deviations from ordered rotation, like non-axisymmetric motions and stellar streams \citep[e.g.][]{Gaia21, Choi22, Jimenez23, Vijayasree25}. Moreover, both Clouds show periods of enhanced star formation that seem to be similar and synchronised between the two galaxies over the last $\sim$3.5~Gyr \citep{Massana22}. Reconstructing the orbits of the Clouds demonstrates that the timings of the interactions between the two galaxies coincide with the found peaks in the star formation history, suggesting a causal link \citep{Martinez-Garcia26}.

The central bar structure of the LMC is offset from the disc of the galaxy, both in the plane of the sky and along the line of sight \citep[e.g.][]{deVaucouleurs72, vanderMarel01a, Nikolaev04}, and seems to be in the process of re-settling after the most recent \citep[$\sim$150~Myr;][]{Zivick18} encounter between the LMC and SMC \citep[see][]{Rathore25}. Measurements of the LMC bar pattern speed using PMs from the \textit{Gaia} data release 3 (DR3) catalogue \citep{Gaia21b} are consistent with a slowly rotating or non-rotating bar \citep[e.g.][]{Jimenez24, Kacharov24}, which might be another consequence of a recent tidal interaction with the SMC \citep{Jimenez25}. There is only tentative evidence so far for a supermassive central black hole in the LMC. While line-of-sight velocities within the inner regions of the LMC cannot rule out the presence of a central black hole \citep{Boyce17}, \citet{Han25} were able to trace back the trajectories of several hyper-velocity stars to the LMC, concluding they can only have been ejected by a massive object ($\sim6\times10^5$\,M$_{\sun}$). A direct detection of the dynamical effects of a black hole with such mass would require PM precisions of a few $\mu$as\,yr$^{-1}$ \citep[see figure 10 of][]{Boyce17}. 

Due to the perturbed nature of the Clouds, pinpointing the dynamical centres remains inconclusive. Modelling the PM field of the LMC \citep[e.g.,][]{vanderMarel14, Wan20, Gaia21, Niederhofer22, Vijayasree25} revealed that the dynamical centre of the stars is displaced from the rotational centre of the neutral \ion{H}{i} gas \citep{Luks92, Kim98} and the photometric centre \citep{vanderMarel01a}. Moreover, there is no agreement across the aforementioned studies about the exact location of the dynamical centre, as different tracers lead to different values.
Due to ever-improving PM measurements we are now in the position to study in detail the disturbed kinematic structure of the LMC and SMC, impacting our understanding of the evolution, interaction history, as well as the internal processes within the two galaxies. However, the innermost regions of the Clouds are still the most elusive, due to high source density and dust attenuation, yet the most interesting ones. New observing facilities will help shedding light on the internal kinematics of the Clouds.

Compared to the LMC, the SMC is characterised by a more disturbed and complex morphology. It is about one order of magnitude less massive than the LMC \citep[e.g.][]{Stanimirovic04, DeLeo24}, thus its shape and dynamic structure has been severely affected by the combined influence of the LMC and the Milky Way. While the older stellar populations follow a regular ellipsoidal shape, the younger stars trace irregular features with a bar-like structure and a wing towards the East \citep[e.g.][]{ElYoussoufi19, Sakowska23}. Additionally, the SMC displays a considerable stretching and even bifurcation of up to $\sim$30~kpc along the line-of-sight depending on the stellar tracer \cite[e.g.][]{Jacyszyn-Dobrzeniecka16, Ripepi17, Tatton21, Dhanush25}. The velocity field of the SMC shows signs of tidal disruption that can be traced to the centre-most regions of the galaxy \citep[e.g.][]{Oey18, Niederhofer18b, Niederhofer21, Zivick18, DeLeo20, Nakano25b}. Whether the stars also follow ordered rotation is largely debated in the literature \citep[see, e.g.][and references therein]{Gaia18, Zivick21, Vijayasree26} and a definitive answer is still lacking.

\begin{figure}
\begin{tabular}{c}
\includegraphics[width=0.45\textwidth]{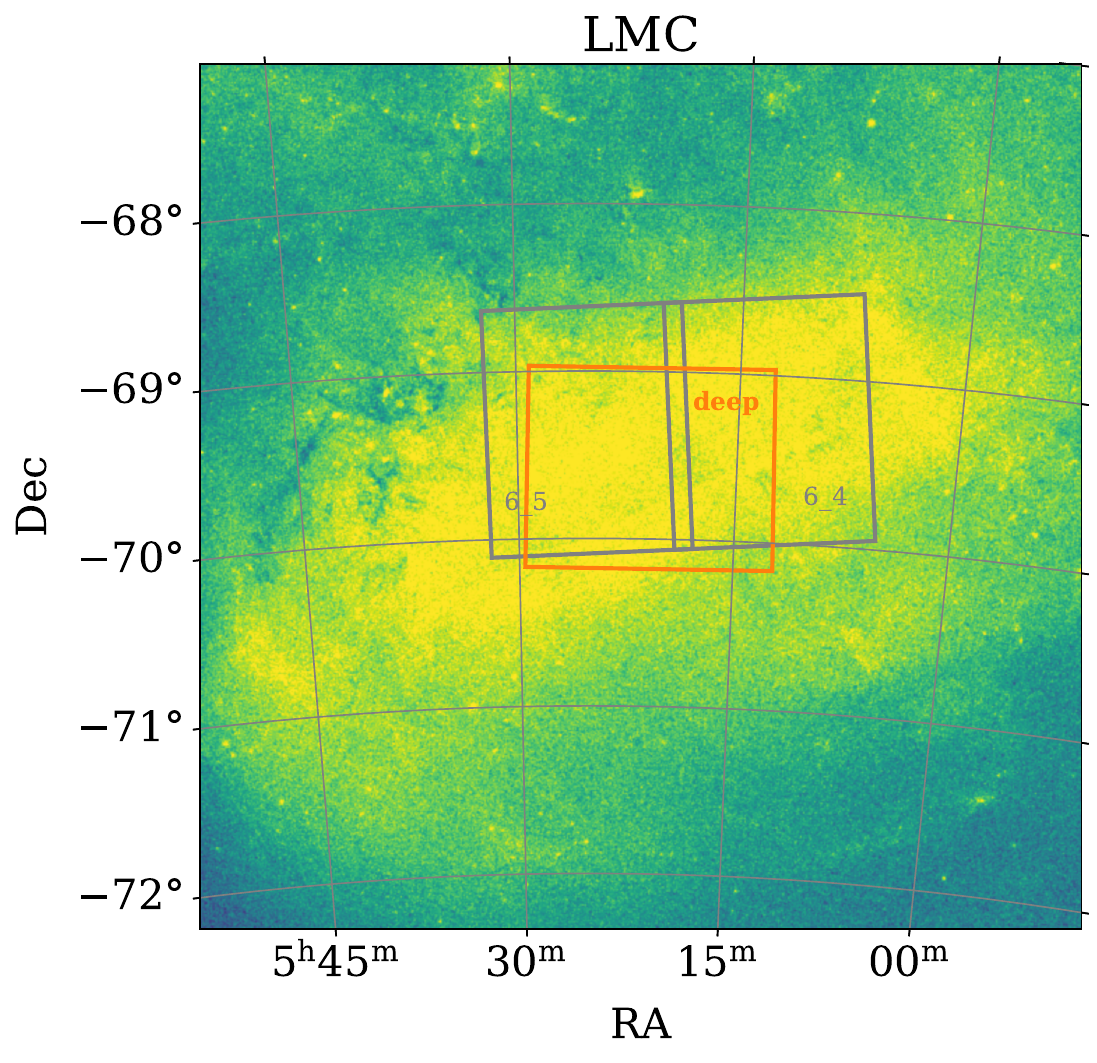} \\
\includegraphics[width=0.47\textwidth]{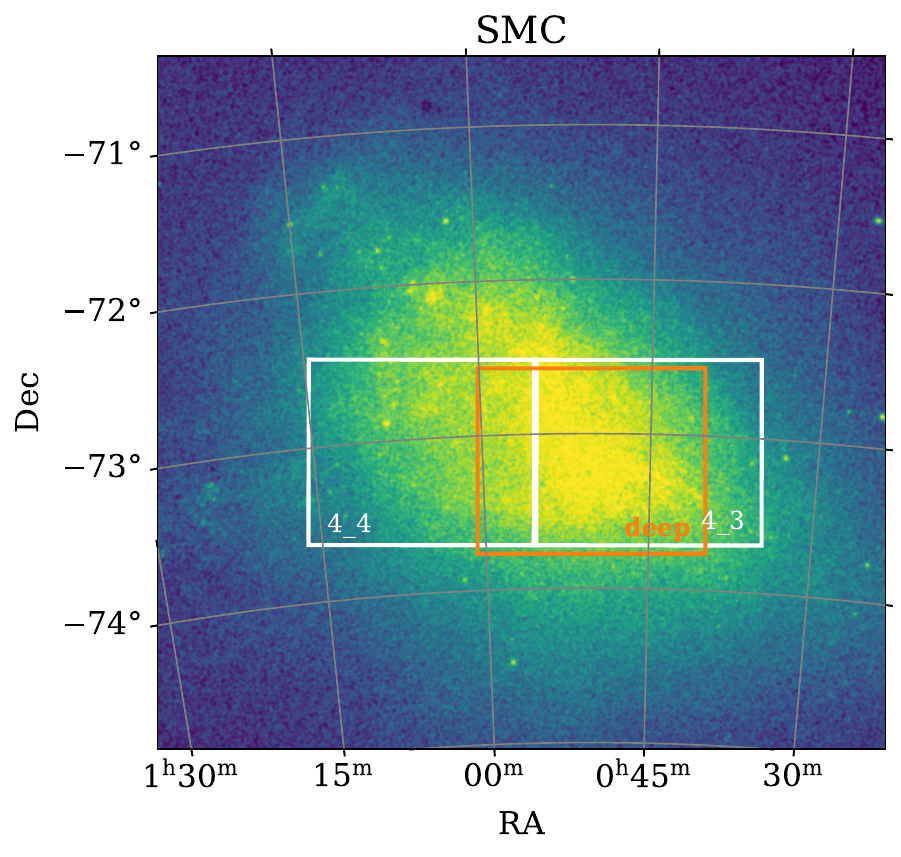} \\

\end{tabular}
\caption{Positions of the VMCDeep tiles (orange) covering the central regions of the LMC (top panel) and of the SMC (bottom panel). Also shown are the tiles and tile numbers of the nominal VMC survey (which are the same for VMCExt) that overlap with the VMCDeep observations. The underlying images show stellar density maps from the \textit{Gaia} DR3 catalogue. 
\label{fig:tile_plots}
}

\end{figure}

The VISTA survey of the Magellanic Cloud system \citep[VMC;][]{Cioni11} has mapped the two galaxies and their associated features from the ground in near-infrared passbands, producing detailed, large-scale maps of their morphological features and star formation histories. 
The observations at near-infrared wavelengths allow to penetrate dusty regions within the Clouds, which would be inaccessible in the optical regime due to dust attenuation. 
Thanks to the multi-epoch nature of the survey, its data have further been used for PM studies \citep[e.g.][]{Niederhofer21, Niederhofer22}. An additional epoch of observations across the entire VMC footprint \citep[VMCExt;][]{Cioni25} extended the time baseline for PM calculations, enhancing the astrometric capabilities of the survey \citep{Vijayasree25, Vijayasree26}. Recently, deep observations of a single VISTA tile covering the densest $\sim$1.5~deg$^2$ areas in the LMC and SMC have been added \citep[VMCDeep;][]{Cioni26} to study the stellar populations in the most crowded regions of the galaxies (see Fig.~\ref{fig:tile_plots}). 
In this work, we capitalise on this unique and extensive data set of the centres of the Clouds. We combine data from the VMC, VMCExt and VMCDeep surveys to derive high-precision stellar PMs, applying the sophisticated methods developed by \citet{Libralato15} and improved by \citet{Griggio24}. These techniques were originally designed for astrometric and photometric measurements using HST data and have been tailored to process VISTA data. \citet{Libralato15} presented a new geometric distortion correction for the VISTA detectors using the globular cluster NGC~5139 as an astrometric reference field and used this to derive PMs for stars within the Galactic globular cluster NGC~6656. They were able to reach a precision of $\sim$1.4~mas\,yr$^{-1}$ for well-measured stars over a time baseline of four years. \citet{Griggio24} built on these methods and re-processed two tiles towards the Galactic Bulge, from the VISTA Variables in the Via Lactea \citep[VVV;][]{Minniti10} survey, using the \textit{Gaia} catalogue to construct an absolute astrometric reference frame. Their data covers a time baseline of about 10 years and their methods allowed them to measure PMs with median precisions of $\sim$0.6--0.7~mas\,yr$^{-1}$ for bright, unsaturated stars.

The structure of the paper is the following: We describe the used data set as well as the individual steps of the photometric and astrometric data reduction routine in Section~\ref{sec:data}. In Section~\ref{sec:pm} we present the methods to determine the PMs and compare the determined PMs to the ones from the \textit{Gaia} DR3 catalogue. In Section~\ref{sec:science_demo}, we demonstrate two science applications of our PM data, a velocity dispersion map of the SMC and a measurement of the bulk motion of the ancient LMC star cluster NGC~1916. We summarise the paper in Section~\ref{sec:conclusions} and suggest future work prospects.

%--------------------------------------------------------------------

\section{Data sets and reduction\label{sec:data}}

\subsection{Data sets}

The VMC survey mapped $\sim$170~deg$^2$ of the Magellanic system in the three near-infrared passbands $YJK_s$ (with central wavelengths of 1.02, 1.25, and 2.15 $\mu$m, respectively). The data have been gathered at the 4.1~m VISTA telescope at Cerro Paranal \citep{Sutherland15}, using the now decommissioned VISTA infrared camera \citep[VIRCAM,][]{Dalton06}, which is composed of a $4\times4$ array of individual detectors. Each detector contains $2048\times2048$ pixels with a mean pixel size of 0$\farcs$339. 
To cover the large gaps between the detectors (90\% and 42.5\% of the chip size in \textit{x} and \textit{y} directions, respectively), a mosaic of six individual pointings (pawprints) is combined to form a single VMC tile, which maps a contiguous sky area of $\sim1.4\times1.1$~deg$^2$, delivering two observations of every sky point (except for the tile's edges). 
The VMC survey started acquiring data in 2009 and finished in 2018. During this time, each tile has been observed for 13 epochs in the $K_s$ filter and for four epochs in the $Y$ and $J$ filters each, with an average time baseline between the first and last observation of two years (for all filters combined). Subsequently, an additional epoch of observation was added to each tile in the $K_s$ filter between the years 2021 and 2023 \citep{Cioni25}. Finally, the VMCDeep programme targeted, using a single VISTA tile, the densest regions within each Cloud. In both galaxies, this tile does not match the original observing pattern of the VMC survey but mainly overlaps with two individual VMC tiles (see Fig.~\ref{fig:tile_plots}). The programme added another 40 epochs in both, the $J$ and $K_s$ filters, which were acquired between 2020 and 2023 \citep[see][for a detailed description of the observing strategy]{Cioni26}. 

Our analysis is based on the un-resampled individual jitter images, since they contain the original astrometric information. Each pawprint image is composed of a number of individual jitter images (to deal with bad pixels and to determine the sky level) that have been taken at small ($<$15$\arcsec$) offsets and then collated together. For the VMC and VMCExt observations, a single pawprint image is composed of five jittered exposures, while for VMCDeep there are nine jittered exposures per pawprint. 
The total exposure time for each jitter image is given by the detector integration time (DIT) multiplied by the total number of individual integrations (NDIT). For the VMC survey, the integration times are: DIT=20~s and NDIT=4 for the $Y$ filter; DIT=10~s and NDIT=8 for the $J$ filter; and DIT=5~s and NDIT=15 for the $K_s$ filter (the same as for the VMCExt observations). For the VMCDeep observations, DIT=10~s and NDIT=2 for the $J$ filter, and DIT=5~s and NDIT=10 for the $K_s$ filter. 
We used the images that have been processed by the Cambridge Astronomy Survey Unit (CASU) using version 1.5 of the VISTA Data Flow System (VDFS) pipeline \citep{Irwin04, Gonzalez18} and retrieved them from the CASU archive\footnote{\href{http://casu.ast.cam.ac.uk}{http://casu.ast.cam.ac.uk}}. 

The photometric reduction routine performs a first- and second-pass photometric run, following the methods described in detail by \citet{Griggio24}. In the following, we provide a brief overview of the main steps involved in the method.

\subsection{First-pass photometry}

As an initial step, we applied to each image file a preprocessing routine that applies masks to the images to flag cosmic rays, as well as bad pixels and saturated stars. It also splits the image files into the individual detectors, so that we can treat them separately. We then derived for each detector an array of spatially-variable effective point spread functions \citep[ePSFs; see][]{Anderson06}, using a sample of bright, unsaturated and isolated stars. To ensure that each ePSF model is created using at least 50 stars, also for detectors covering regions of low stellar density, we allowed the array to vary from $5\times5$ down to $1\times1$ grid cells. Using these ePSF models, we performed a first-pass photometric run, providing a preliminary list of positions and fluxes of the stars in the individual detectors for all epochs, which will be used in the next steps of the reduction routine.

\subsection{Master frame\label{sec:master_frame}}

The next step is to construct a common frame of reference that will be used to combine the astrometry and photometry of the individual detector catalogues from the first-pass photometry. We refer to this as the master frame. We used the \textit{Gaia} DR3 astrometric frame \citep{Gaia23} as our reference on to which we registered our measured stellar positions. For simplicity, we defined the master frame such that the $X$ and $Y$ axes point towards the eastern and northern direction and chose a pixel scale of 0.339~arcsec\,pixel$^{-1}$. To transform the first-pass catalogues to the master frame, we started by applying the geometric distortion solution from \citet{Libralato15} to the raw measured stellar positions, which converts the stellar positions within all detectors from a given exposure into a common, distortion-free meta system. Given the wide field-of-view of VIRCAM ($\sim1.3\times1.0$~deg$^2$) combined with the large shifts between different pawprints, as well as the offsets between the VMC and VMCDeep tiles, there are non-negligible projection effects that we need to take into account before we can transform the individual exposure catalogues to a common reference system. Exposures that are taken at different pointings lie within different tangent planes, thus they need to be projected onto the same plane. For this purpose, we first transformed the distortion corrected positions into RA and Dec sky coordinates applying a reverse tangent-plane projection, using the centre coordinates of each pawprint image (as given in the FITS header) as the tangent point of the projection \citep[see, e.g.][]{Bedin18}. Employing the forward projection, we subsequently transformed the sky coordinates back into a common tangent plane, this time using the central pointing coordinates of the \mbox{VMCDeep} tile as the common tangent point. 

To use the positions in the \textit{Gaia} DR3 catalogue as astrometric reference points, we first adjusted them to the coordinates at the mean observing epoch of each VISTA observation, using their PMs (but neglecting the contribution from annual parallax shifts) as measured by \textit{Gaia} (the positions in the \textit{Gaia} DR3 catalogue refer to epoch 2016.0). Next, we projected the PM shifted positions to the same tangent plane as the VISTA observations. To avoid negative pixel values in the master frame, we additionally shifted the frame by an arbitrary amount of 10\,500 pixels in each coordinate. Finally, we cross-identified sources in the \textit{Gaia} catalogue and the individual first-pass catalogues (now on the same tangent plane) and used bright, well-measured stars in common to derive the coefficients of a general six parameter linear transformation from the detector system to the master frame.

For each epoch and filter, we created a first-pass master catalogue by averaging together the transformed master-frame positions from each individual exposure. To derive the mean magnitude for each star we needed to calibrate the instrumental magnitudes\footnote{defined as $-2.5\cdot$log(flux)}, as given in the single-exposure catalogues, to the same photometric system first. For this, we used the \textit{Gaia}--2MASS crossmatched catalogue to register the photometry to the 2MASS system. 
We used bright and well-measured stars (with instrumental magnitudes $>-14$ in a given filter to avoid saturation effects) in common between the 2MASS and VISTA catalogues to derive the photometric zero-points individually for each detector. As discussed by \citet{Griggio24}, the VISTA and 2MASS filters are not exactly the same, so for an accurate calibration, other factors, like colour terms, need to be taken into account. However, these corrections are less than a few hundredths of a magnitude. Since the main focus here is on precise astrometry, and this calibration is only done to create a preliminary catalogue, these factors can be neglected at this stage\footnote{We also note that variable stars in our selection might slightly influence the final derived zero-points.}.

\subsection{Second-pass photometry}

For the next stage, we performed a second-pass photometric run, using an adapted version of the \texttt{Fortran} software \texttt{KS2}, originally developed by J. Anderson to process HST data \citep[see, e.g.][for an in-depth description of the code]{Sabbi16, Bellini17}. \citet{Griggio22,Griggio23} customised \texttt{KS2} to work with the specifications of ground-based, wide-field instruments and, later, \citet{Griggio24} further tailored the code for the analysis of \mbox{VIRCAM} data.

For each filter, we collected all exposures from a single epoch (that is, six pawprint observations used to construct a full tile, usually taken within the same night) and ran \texttt{KS2} separately for each epoch. 
\texttt{KS2} uses as an input the products from the previous steps, like the derived ePSF models and the transformations of each exposure to the master frame. For the transformations, the modified version of \texttt{KS2} also takes projection effects, as discussed in Section~\ref{sec:master_frame}, into account. The code further employs the first-pass master catalogue to construct masks around bright and saturated stars in order to suppress spurious detections in their diffraction spikes and extended PSF features. With this collection of information, \texttt{KS2} is able to find and measure stars in all individual exposures simultaneously. In a nutshell, \texttt{KS2} starts by mapping all exposures to the master frame and divides it into small square areas. Then, beginning with the brightest stars, it iteratively detects sources and measures their positions and fluxes within $5\times5$ pixel apertures. Within each iteration, stars detected in the previous steps are subtracted from the image and the code searches for fainter stars that remained undetected so far. Meanwhile, the criteria for finding stars get more relaxed from one iteration to the next. By including the flux profile of the newly found stars into the fits of the already detected stars, their measurements are also improved within each iteration. As a final output, \texttt{KS2} provides for each star a robust average of its flux and position on the master frame, together with the following quality parameters: the photometric root-mean-square of the individual exposures, \texttt{RMS}; the quality-of-fit parameter \texttt{QFIT}, which indicates how well a
source is fitted by the PSF model (a value close to zero corresponds to a good fit\footnote{This is different to the output of the original HST version of \texttt{KS2}, where \texttt{QFIT} values are between 0 and 1, with a value of 1 corresponding to a perfect fit.}); and the shape parameter \texttt{RADXS}, which measures how extended a source is with respect to the
PSF model \citep{Bedin08}. Apart from this deep catalogue, \texttt{KS2} also provides individual catalogues for each exposure that list the raw positions on the detector and the neighbour-subtracted flux for each detected star.

\subsection{Photometric calibration}

For each filter, we collated the deep \texttt{KS2} catalogues from the individual epochs to form a single averaged photometric catalogue that we registered on the VISTA system \citep[as calibrated through the VDFS by][]{Gonzalez18}. To do so, we first retrieved the calibrated aperture-photometric catalogues of the VMCDeep observations from the VISTA Science Archive\footnote{\href{http://vsa.roe.ac.ukl}{http://vsa.roe.ac.ukl}} \citep[VSA;][]{Cross12} and identified stars in common between the VSA catalogue and each individual epoch catalogue. From these stars, we selected bright (instrumental magnitudes $\le-$10~mag) and well-measured (\texttt{QFIT}$\le$0.04) sources in the \texttt{KS2} catalogues to derive the zero points for each epoch and filter. Finally, we derived for each star a mean magnitude for all filters by taking the 2.5$\sigma$-clipped average of all calibrated magnitudes, excluding also measurements with a \texttt{QFIT} value larger than the 95th percentile of all measurements of that star.

%--------------------------------------------------------------------

\section{Proper motions \label{sec:pm}}

For the actual PM calculations, we first defined for each Cloud a set of reliably-measured stars, the master catalogue, for which we want the motions to be determined. We started by cleaning the single-epoch \texttt{KS2} catalogues for bad measurements that would result in poor PM fits. In each catalogue, we removed stars with instrumental magnitudes fainter than $-4.5$~mag and with \texttt{QFIT} parameters larger than 1.0 and additionally excluded stars that do not follow the general trend of \texttt{QFIT} as a function of the instrumental magnitude (see Figure~\ref{fig:pm_star_selection} for an example). Subsequently, we selected for each Cloud a few (four to five) single-epoch catalogues with the most sources that come from observations taken close in time (within a couple of days, for their positions to be at the same reference epoch). The joint product of these lists comprises our final master catalogue.

\subsection{Boresight correction \label{sec:boresight}}

\begin{figure*}
\begin{tabular}{ccc}
\includegraphics[width=0.3\textwidth]{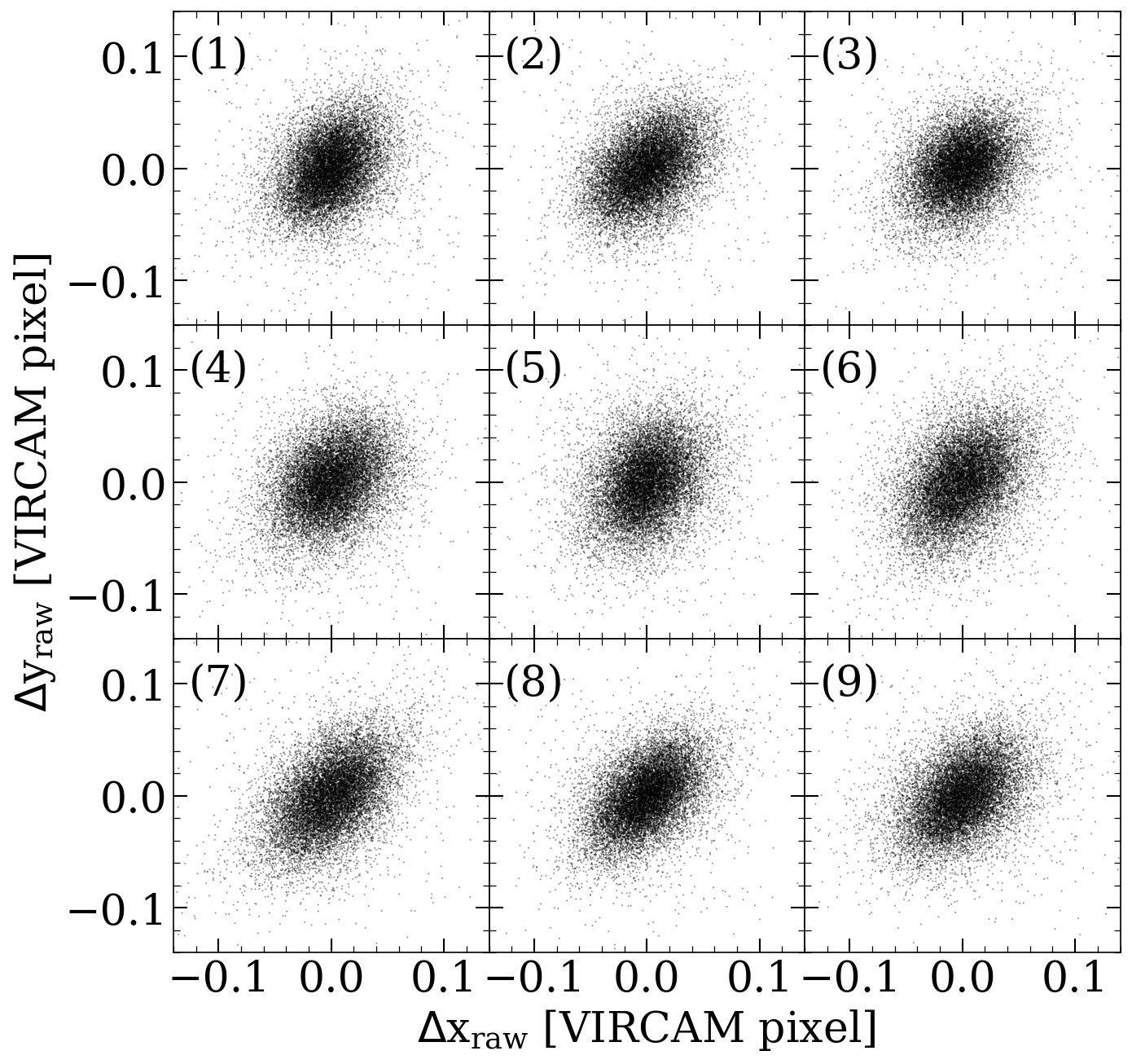} &
\includegraphics[width=0.34\textwidth]{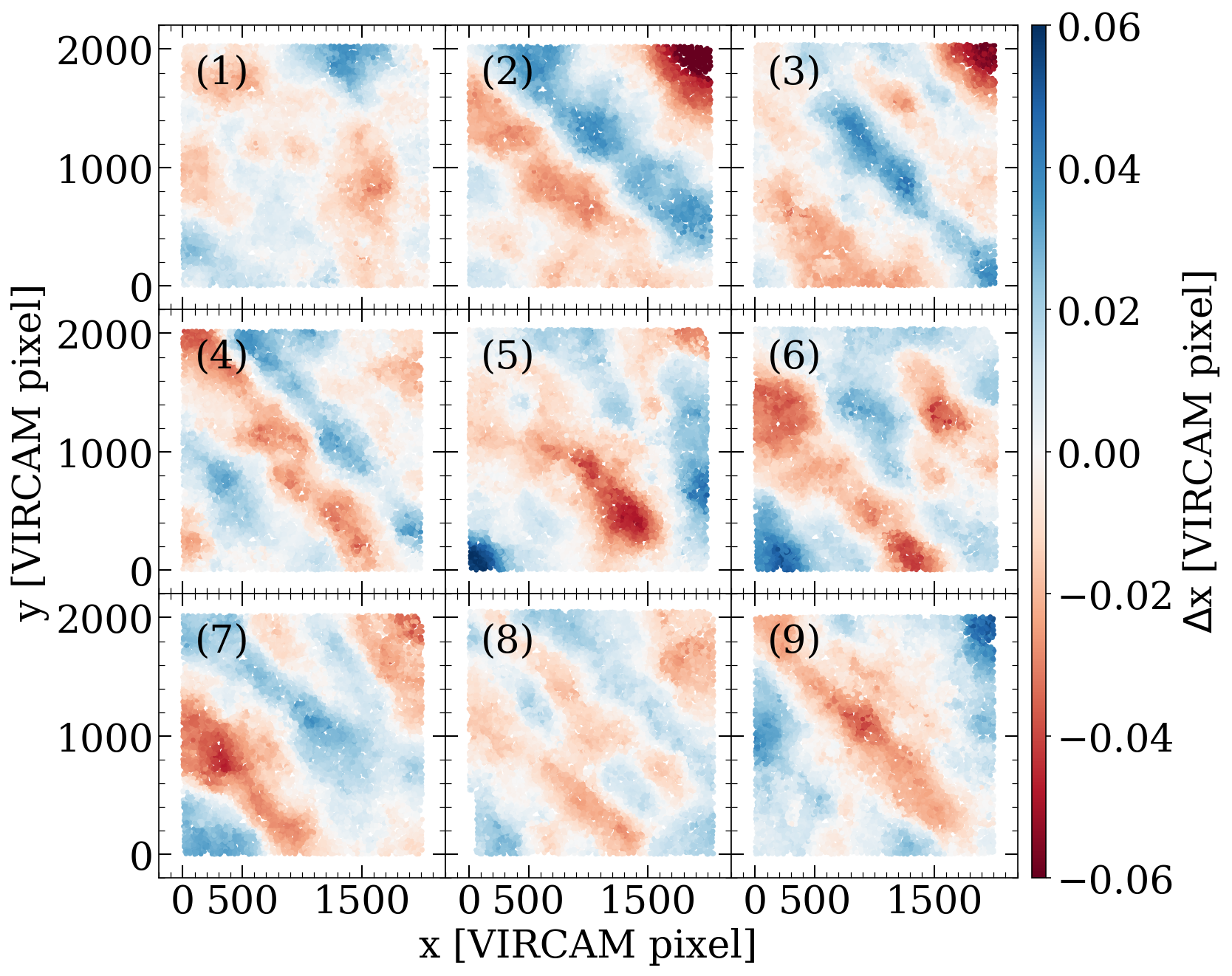} &
\includegraphics[width=0.3\textwidth]{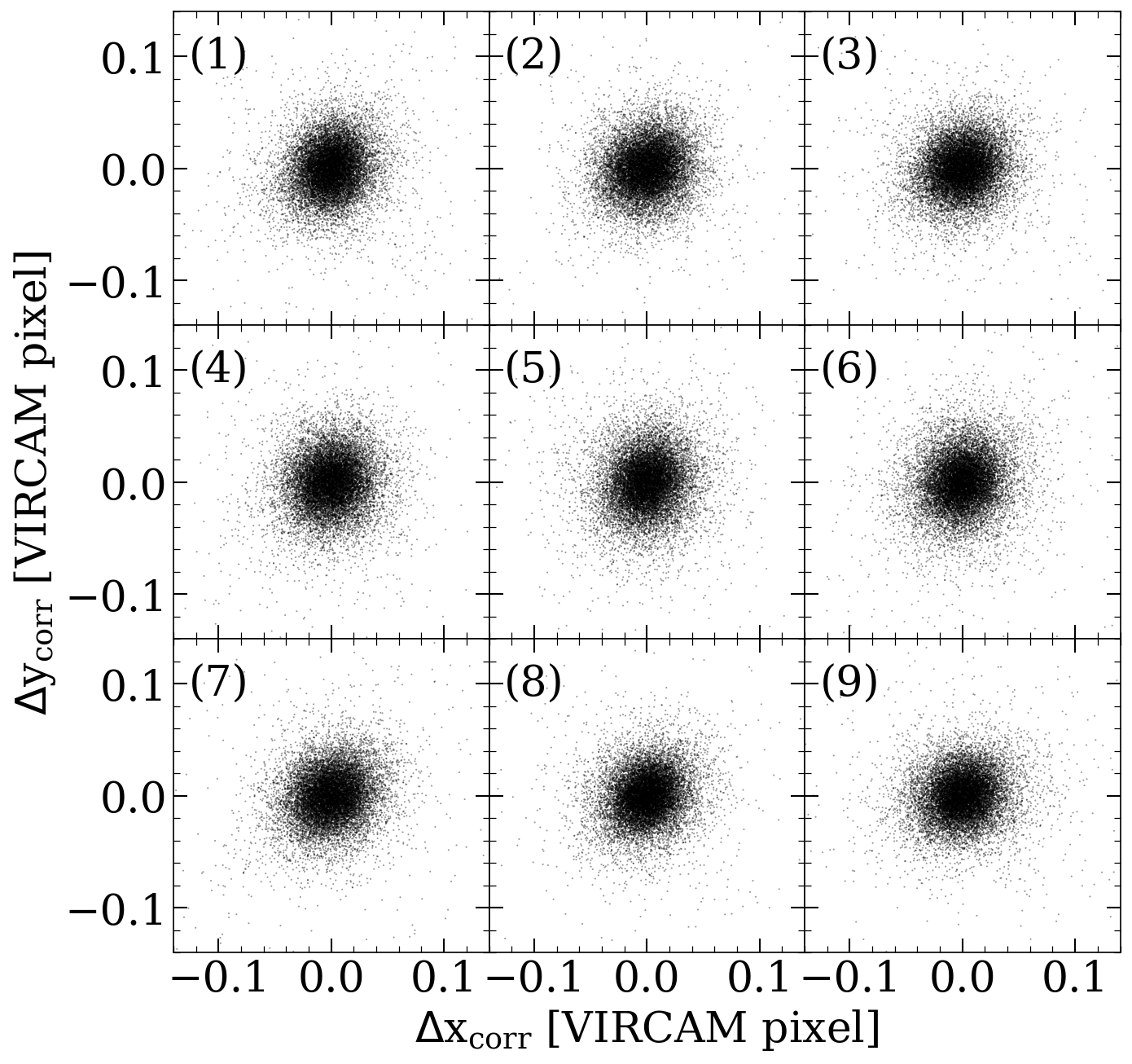} \\

\end{tabular}
\caption{Left panel: Positional offsets on the distortion-corrected master frame of stars in common between the \textit{Gaia} and VISTA catalogues. The individual sub-panels correspond to the nine consecutive jitter exposures (numbered in temporal order) that form a single pawprint image in the VMCDeep tile. Middle panel: Illustration of the 
spatial offsets before and after the boresight correction
as a function of position on a single VIRCAM detector. The sub-panels correspond to the same jitter exposures as in the left panel. The varying effects of the atmospheric image motion between consecutive exposures are evident. Right panel: Same as the left panel, but after the boresight correction has been applied. 
\label{fig:boresight}
}

\end{figure*}

One inherent issue with ground-based astrometry that limits the achievable precision is the effect of atmospheric turbulence. As discussed by \citet{Platais02} and \citet{Libralato14, Libralato15}, this atmospheric noise is most severe for exposure times $<$30~sec, as the semi-periodic and correlated shifts of stars in atmosphere cells do not entirely cancel out during these short timescales. Longer exposure times significantly attenuate the effects of this so-called atmospheric image motion. For VVV observations, which have exposure times of only $\sim$4~sec, \citet{Libralato15} and \citet{Griggio24} showed that the atmospheric noise prevents them to measure stellar positions within a single exposure image with a precision better than $\sim$0.1~pixels ($\sim$35~mas, see figure~2 by \citealt{Griggio24}). For the VMC and VMCDeep observations, we expect the influence of the atmosphere noise to be less severe, since the exposure times of the single jitter images are about 75~sec for VMC and between 20~sec and 50~sec for \mbox{VMCDeep}. To illustrate the effect, we show in the left panel of Figure~\ref{fig:boresight} the differences of the stellar positions on the master frame as measured by \textit{Gaia} and VISTA. Each panel corresponds to one of nine consecutive jitter exposures in the $K_s$ filter. 
Compared to the VVV study, the atmospheric effect is less pronounced but still visible as distinct patterns in the residuals for the different exposures. 

To mitigate the effects of atmospheric image motion and to improve their astrometric precision, \citet{Griggio24} applied local corrections, the so-called ``boresight'' correction \citep[e.g.][]{Anderson10b, Bedin14}, to the measured stellar positions in the single-exposure catalogues. Here, we follow the same approach to refine our astrometric measurements. In essence, we first projected stellar positions in the single-exposure catalogues to the master frame, as described in Section~\ref{sec:master_frame}. Then, for each source in the catalogue, we selected a sample of neighbouring reference stars. These stars were chosen to have a well-measured match in the \textit{Gaia} catalogue and are at most 300~pixels away from the target source. For each source we required at least 15 reference stars for the correction. We calculated the mean difference between their master-frame positions and those given by \textit{Gaia}. This residual value corresponds to the boresight correction. Finally, we transformed the positions of each star coming from all exposures to the master frame, applying the respective boresight corrections, and averaged the positions, with the error of the mean as an estimate of the associated uncertainty. We applied this correction separately for each epoch. 

The effect of the correction can be best seen when looking at the differences of the stellar positions before and after the boresight correction as a function of the position on the detector (Figure~\ref{fig:boresight}, middle panel). The correlated and time-dependent patterns of the displacements is evident. 
The right panel of Figure~\ref{fig:boresight} shows the positional residuals after the boresight correction has been applied. The distributions are now much tighter and more symmetric. The residuals within the individual exposures have standard deviations of about 0.03~pixels ($\sim$10~mas). This value is similar to the obtained precision by \citet{Griggio24} for the VVV data after the boresight correction ($\sim$12~mas) and is also in accordance with the astrometric precision of the geometric distortion correction \citep[$\sim$8~mas;][]{Libralato15}.

\subsection{PM calculation \label{sec:pm_calc}}

We used the averaged, boresight-corrected catalogues from each epoch to determine the stellar PMs. These catalogues were cross-matched with our master catalogue and ordered the same way, to identify the same stars in each epoch. We fitted the stellar positions as a function of time with a linear relation using a maximum likelihood approach and determined the best-fitting values, along with estimates of their associated uncertainties, for the stellar positions at the reference epoch ($X_0$, $Y_0$) and the motions of the stars in $X$ and $Y$ direction ($\mu_X$, $\mu_Y$). As the reference epoch $t_0$, we used 2021.6 for the SMC and 2022.8 for the LMC (the epochs of the master catalogues). In fitting the linear relation, we further allowed for a scaling factor on the uncertainties of the stellar positions as a free parameter to be determined. 
To explore the posterior probability space, we employed the Markov Chain Monte Carlo (MCMC) sampler \texttt{emcee} \citep{Foreman-Mackey13} which is a \texttt{python} implementation of the affine-invariant MCMC ensemble sampler \citep{Goodman10}. The fits are performed for each coordinate separately. We ran the MCMC for 5000 steps using an ensemble of 32 walkers, discarding the first 200 steps as the burn-in phase. The final values for $X_0$, $Y_0$, $\mu_X$ and $\mu_Y$, and their corresponding uncertainties, are then determined as the 50th, 16th, and 84th percentiles of the final marginalised distributions. Since the master frame is already oriented such that $X$ points towards the East and $Y$ points towards the North, the stellar motions $\mu_X$, $\mu_Y$ can be converted to $\mu_{\alpha}\mathrm{cos}(\delta)$ and $\mu_{\delta}$ by first multiplying them with the pixel scale of 0\farcs339~pixel$^{-1}$ and then projecting them from the master frame to sky frame, using the same tangent points as defined in Section~\ref{sec:master_frame}.
Note that these motions are already on an absolute scale, since the epoch catalogues have been all anchored to the \textit{Gaia} reference system. In total, we measured PMs for $\sim$2\,100\,000 and $\sim$1\,100\,000 sources within the LMC and SMC, respectively. Figure~\ref{fig:cmd_vpd} shows for both galaxies the resulting vector-point diagrams, as well as the $K_s$ vs $J-K_s$ colour-magnitude diagrams of all stars with measured PMs. 

\begin{figure}
    \centering
    \includegraphics[width=\columnwidth]{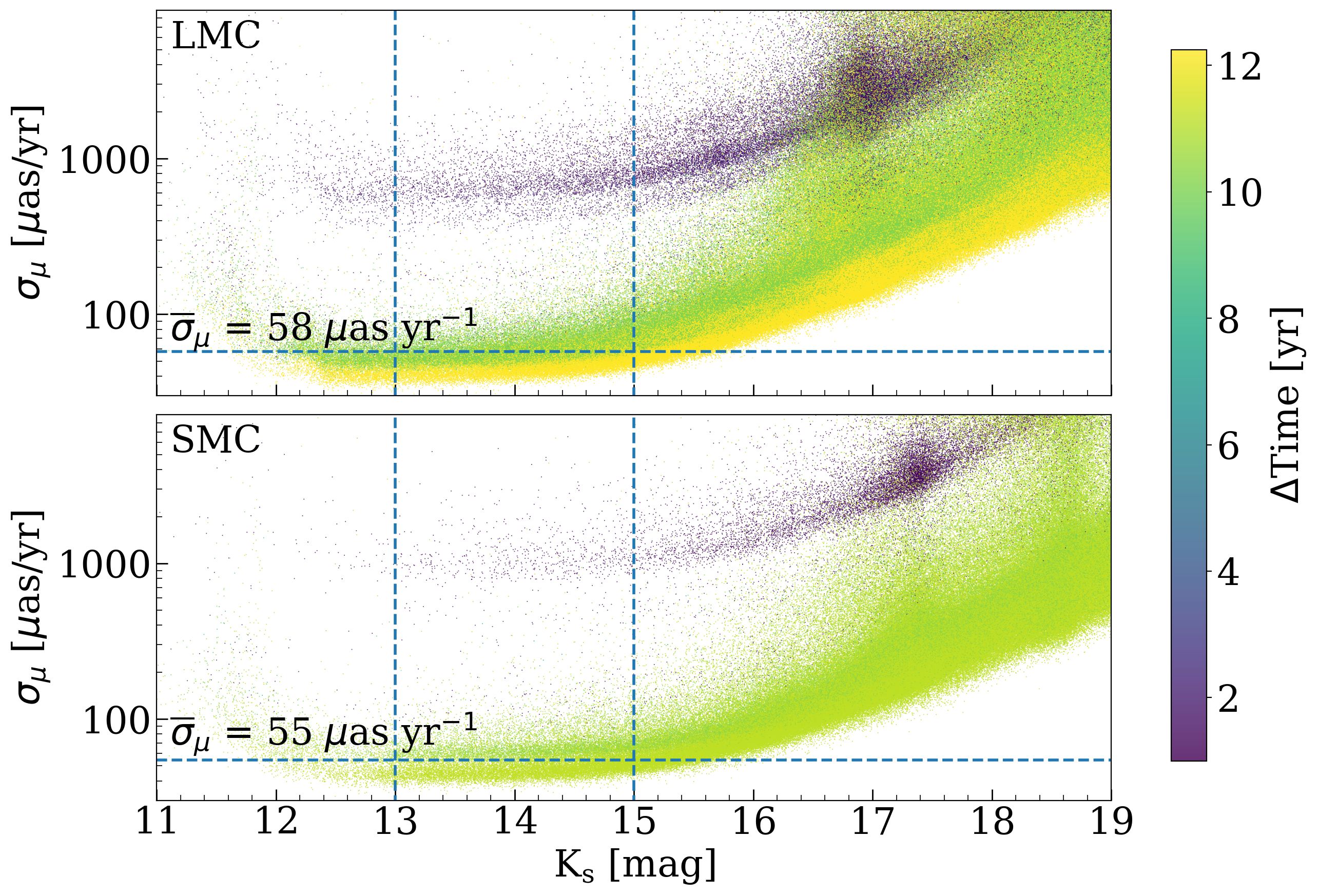}
\caption{One-dimensional PM uncertainties as a function of $K_s$ magnitude for the LMC (top panel) and SMC (bottom panel). In both panels, sources are colour-coded by the time baseline used for the PM determination. Well-measured, unsaturated stars with 13~mag $\le K_s \le$15~mag (indicated by the two dashed vertical lines) reach median nominal precisions of 58~$\mu$as\,yr$^{-1}$ (LMC) and 55~$\mu$as\,yr$^{-1}$ (SMC), respectively. The feature at $K_s\sim17$~mag in both panels is caused by the higher number of stars at the position of the red clump.
\label{fig:epm}}

\end{figure}

To illustrate the quality of the PMs that we achieved with our methods, Figure~\ref{fig:epm} presents the one-dimensional average PM errors (defined as $\sqrt{(\sigma \mu_{\alpha}\mathrm{cos}(\delta))^2 + (\sigma \mu_\delta)^2}/\sqrt{2}$) as a function of the $K_s$ magnitude for the LMC (top panel) and the SMC (bottom panel). For well-measured, unsaturated stars in the magnitude range $13 \le K_s \le 15$, we reach median PM precisions $\overline{\sigma}_{\mu}$ of 58~$\mu$as\,yr$^{-1}$ for the LMC and 55~$\mu$as\,yr$^{-1}$ for the SMC. 
Prior studies using the VMC data achieved PM precisions between $\sim$1.5~mas\,yr$^{-1}$ \citep[combining VMC and VMCExt with a time baseline of $\sim$10 years;][]{Vijayasree25, Vijayasree26} and $\sim$5~mas\,yr$^{-1}$ \citep[based on VMC data alone, with a time baseline of $\sim$2 years;][]{Niederhofer21, Niederhofer22}. 
Thus, our measurements comprise a substantial improvement compared to these studies.

\subsection{Comparison with \textit{Gaia} \label{sec:gaia_compar}}

\begin{figure*}
\begin{tabular}{cc}
\includegraphics[width=0.48\textwidth]{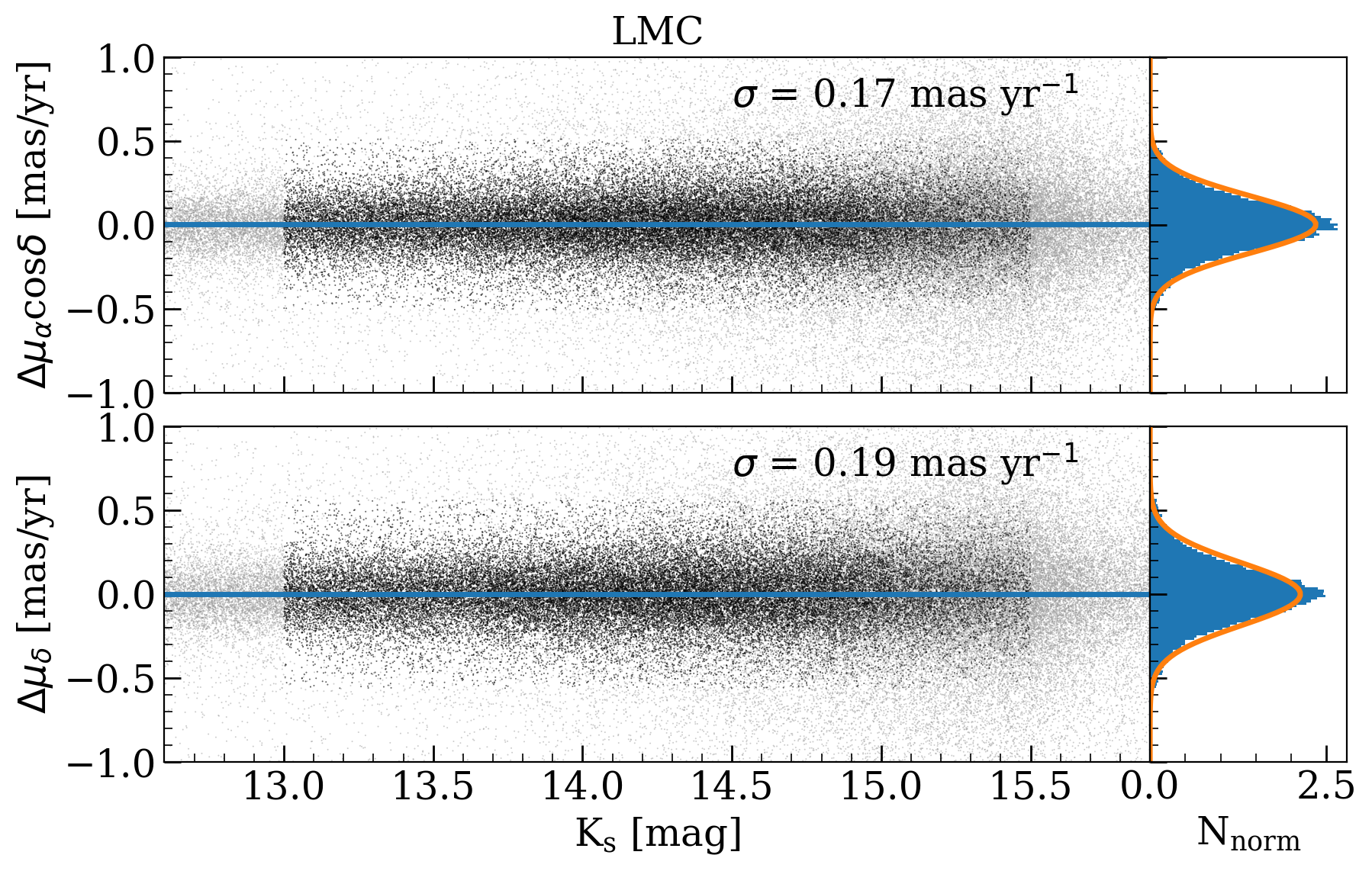} & 
\includegraphics[width=0.48\textwidth]{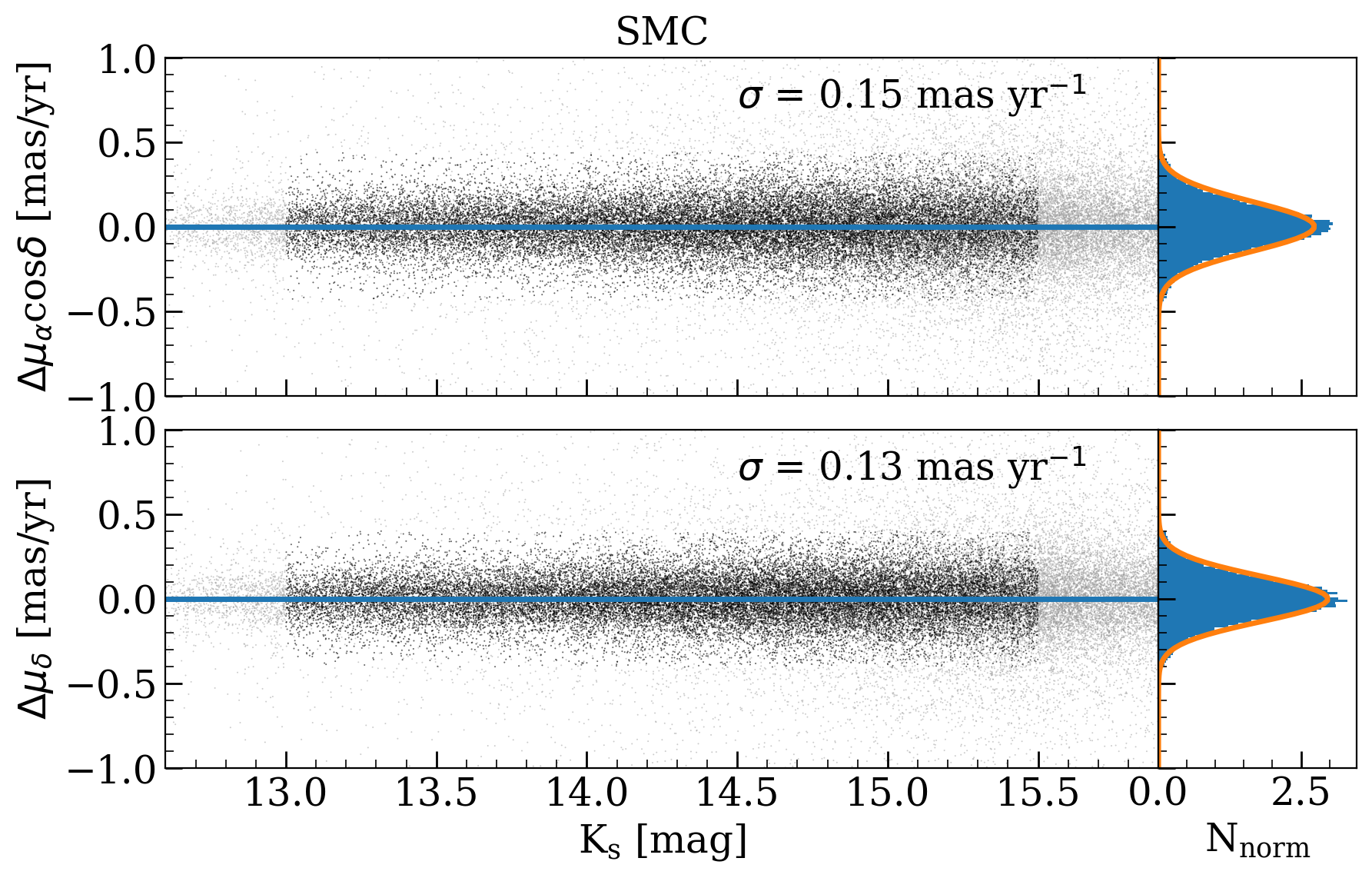} \\

\end{tabular}
\caption{Difference between PMs determined in this work and the ones from \textit{Gaia}, as a function of $K_s$ magnitude (top panels: $\mu_{\alpha}\mathrm{cos}\delta$; bottom panels: $\mu_{\delta}$). The left panels show the comparison for the LMC, and the right panels for the SMC. In each panel, the blue solid line indicates the median PM difference of well-measured stars in both samples (black points). The blue histogram in each panel illustrates the number distribution of the black points and the orange solid line corresponds to the best-fitting Gaussian to that distribution. The standard deviation of this Gaussian is stated in each panel. 
\label{fig:gaia_compar_mag}
}

\end{figure*}

To evaluate the reliability and accuracy of our PMs, we compared them to the PMs from \textit{Gaia} DR3. Figure~\ref{fig:gaia_compar_mag} shows as light grey points the differences in $\mu_{\alpha}\mathrm{cos}\delta$ and $\mu_{\delta}$ as a function of the $K_s$ magnitude, for all stars in common between the VISTA and \textit{Gaia} catalogues (left panel: LMC, right panel: SMC). To assess the consistency between the two datasets, we selected a subsample of stars with high-quality measurements in both catalogues, shown as black points in Figure~\ref{fig:gaia_compar_mag}. To select these stars we applied the following quality criteria: $K_s$ magnitudes between 13.0~mag and 15.5~mag (where the distribution of PM uncertainties as a function of $K_s$ is approximately flat), \textit{Gaia} $G$ magnitudes between 13.0~mag and 18.0~mag\footnote{The bright limit here is set by the magnitude at which  the central pixel of stars saturates, thus measurements of brighter stars are less precise. The faint limit is chosen such that most stars have PM uncertainties less than 0.1~mas\,yr$^{-1}$}, PM uncertainties less than 0.2~mas\,yr$^{-1}$ in the VISTA catalogue and less than 0.1~mas\,yr$^{-1}$ in the \textit{Gaia} catalogue, and measured in at least 70 VISTA epochs, with a minimum time baseline of 10~years. The median offset of the well-measured stars is illustrated by the blue horizontal line in each panel. 
For the sample of well-measured stars, we found median offsets of less than 0.5~$\mu$as\,yr$^{-1}$ along the RA and Dec directions for both Clouds. For the entire sample of stars, the median offset is $\sim$7~$\mu$as\,yr$^{-1}$ for the LMC and $\sim$5~$\mu$as\,yr$^{-1}$ for the SMC. The blue histograms show the normalised number distribution of the residuals of the black points and the orange curve follows the best-fitting Gaussian to the discrete distribution of the residuals. The standard deviations of the fitted Gaussian functions are provided in all panels. The dispersion can be seen as a convolution of the measurement uncertainties of \textit{Gaia} with the ones of VISTA. The mean nominal error within our sample of well-measured \textit{Gaia} stars is $\sim$0.07~mas\,yr$^{-1}$, which would result in a deconvolved dispersion of $\sim$0.14~mas\,yr$^{-1}$ for the LMC and $\sim$0.12~mas\,yr$^{-1}$ for the SMC. These values are larger than the mean PM uncertainties that we obtained for bright stars (see Figure~\ref{fig:epm}), suggesting our PM uncertainties might be underestimated. To assess the level of underestimation, we followed the method described by \citet{Luna23}. In brief, we examined the distribution of the differences between the VISTA and \textit{Gaia} PMs, normalised by the combined uncertainties $(\Delta\mu/\sigma_{\Delta\mu})$. If the values from both catalogues agree with each other within the uncertainties then this normalised distribution is expected to be a Gaussian with a standard deviation of unity. The distribution becomes broader if the uncertainties in one dataset are underestimated. Following equation 3 of \citet{Luna23}, we determined the global inflation factor $r$ by which the VISTA uncertainties need to be scaled in order to bring the standard deviation of the normalised differences to unity. Figure~\ref{fig:inflation-factor} shows the normalised distributions of the PM differences (blue curves). For both galaxies, the standard deviations for both PM components are larger than unity. Assuming that the \textit{Gaia} uncertainties are well-defined and accurate,  our uncertainties might be underestimated by a factor of $\sim$2.0 for the SMC and a factor of $\sim$2.7 for the LMC. The orange curves in Figure~\ref{fig:inflation-factor} show the normalised distributions after the VISTA uncertainties have been scaled by $r$. However, performing the analysis of the velocity dispersion of the SMC presented in Section~\ref{sec:smc_vel_disp} using the inflated uncertainties leads to unrealistically low values for the dispersion ($\lesssim$5~km\,s$^{-1}$). Thus, the inflation factors we obtained are certainly too large, indicating that the PM uncertainties from the \textit{Gaia} DR3 catalogue in the crowded inner regions of the Clouds are not free from systematics.

\begin{figure*}
    \centering
    \includegraphics[width = \linewidth]{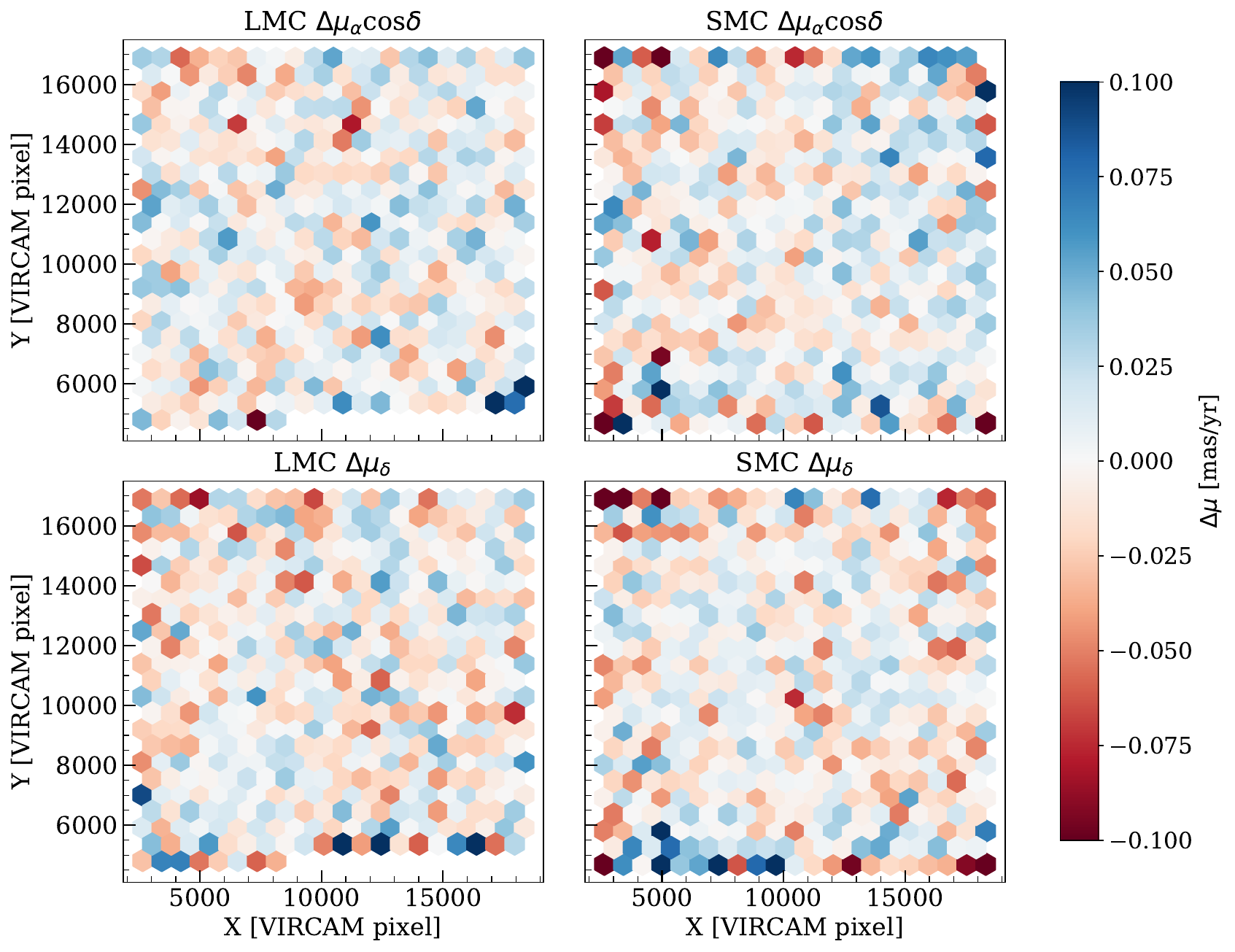}
\caption{Comparison between PMs from VISTA derived in this work and PMs from \textit{Gaia} DR3 as a function of position on the master frame. The left panels show the differences for the LMC in $\mu_{\alpha}\mathrm{cos}\delta$ (top) and in $\mu_{\delta}$ (bottom), whereas the right panels show the same for the SMC. In each panel, the bins are coloured according to the 3$\sigma$-clipped median difference. 
\label{fig:gaia_compar_detector}
}
\end{figure*}

We also investigated whether there are any spatially-dependent systematic effects between the \textit{Gaia} and VISTA PMs. Figure~\ref{fig:gaia_compar_detector} shows maps of the local PM residuals on the master frame, determined from the sample of well-measured stars defined in the previous paragraph. To construct these maps, we divided the master frame into a grid of $20\times20$ hexagon bins and determined for each bin the 3$\sigma$-clipped median PM offset. We can see that the PMs that we determined for both galaxies are in good agreement with \textit{Gaia}. Moreover, the PM differences in all tiles show a flat distribution, suggesting negligible systematic effects.

%--------------------------------------------------------------------

\section{Science case demonstrations \label{sec:science_demo}}

To demonstrate the range of possibilities of our PM data sets, we present here two science applications. We exploited the high precision of the measured PMs to map for the first time the velocity dispersion across the central parts of the SMC and determine the motion of the massive, ancient \citep[$\sim$12~Gyr, $\sim$6$\times10^5$\,M$_{\sun}$; e.g.][]{Mackey03, McLaughlin05} LMC star cluster NGC~1916, by combining our astrometric data with photometric measurements from HST.

\subsection{Velocity dispersion map of the SMC \label{sec:smc_vel_disp}}

\begin{figure}
\begin{tabular}{c}
\includegraphics[width=0.46\textwidth]{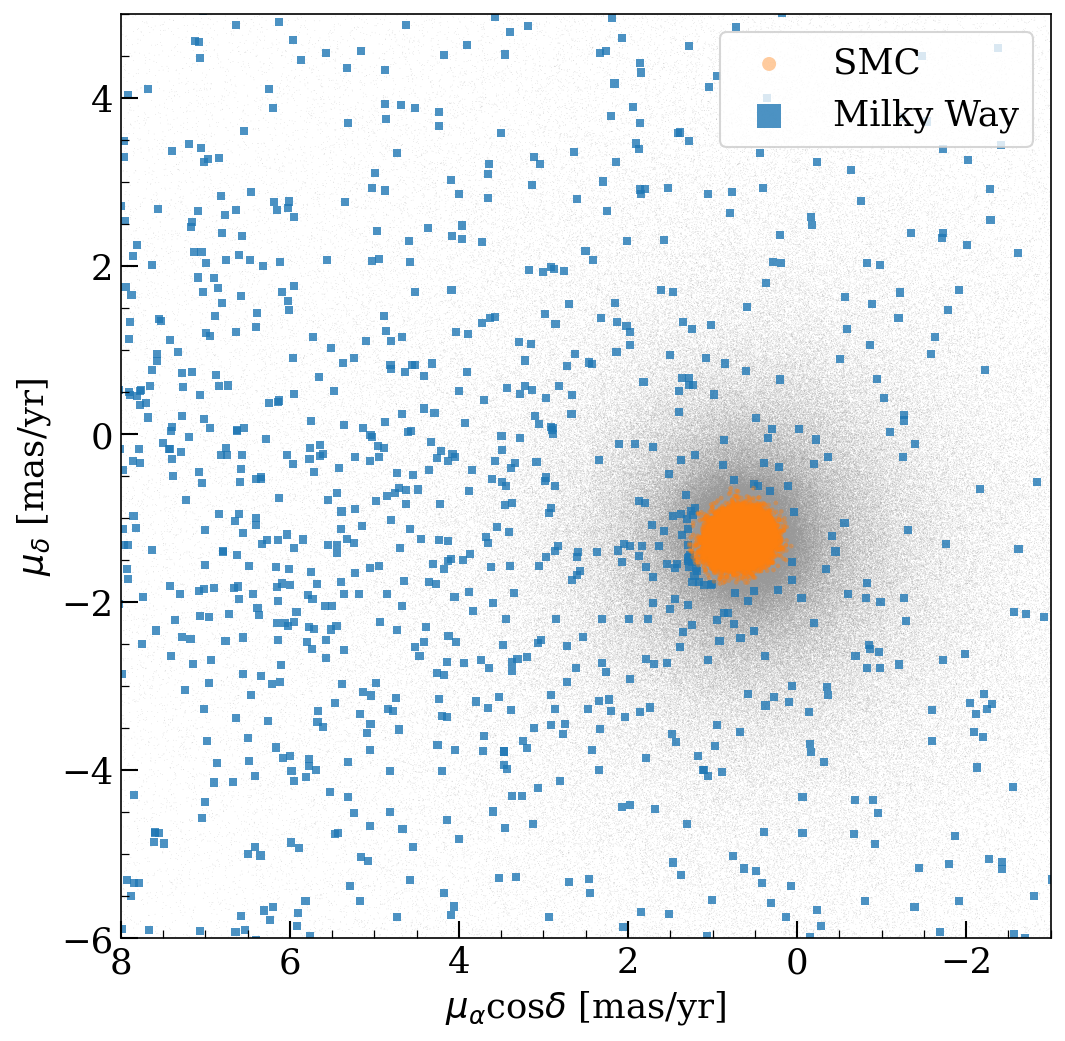} \\
\includegraphics[width=0.48\textwidth]{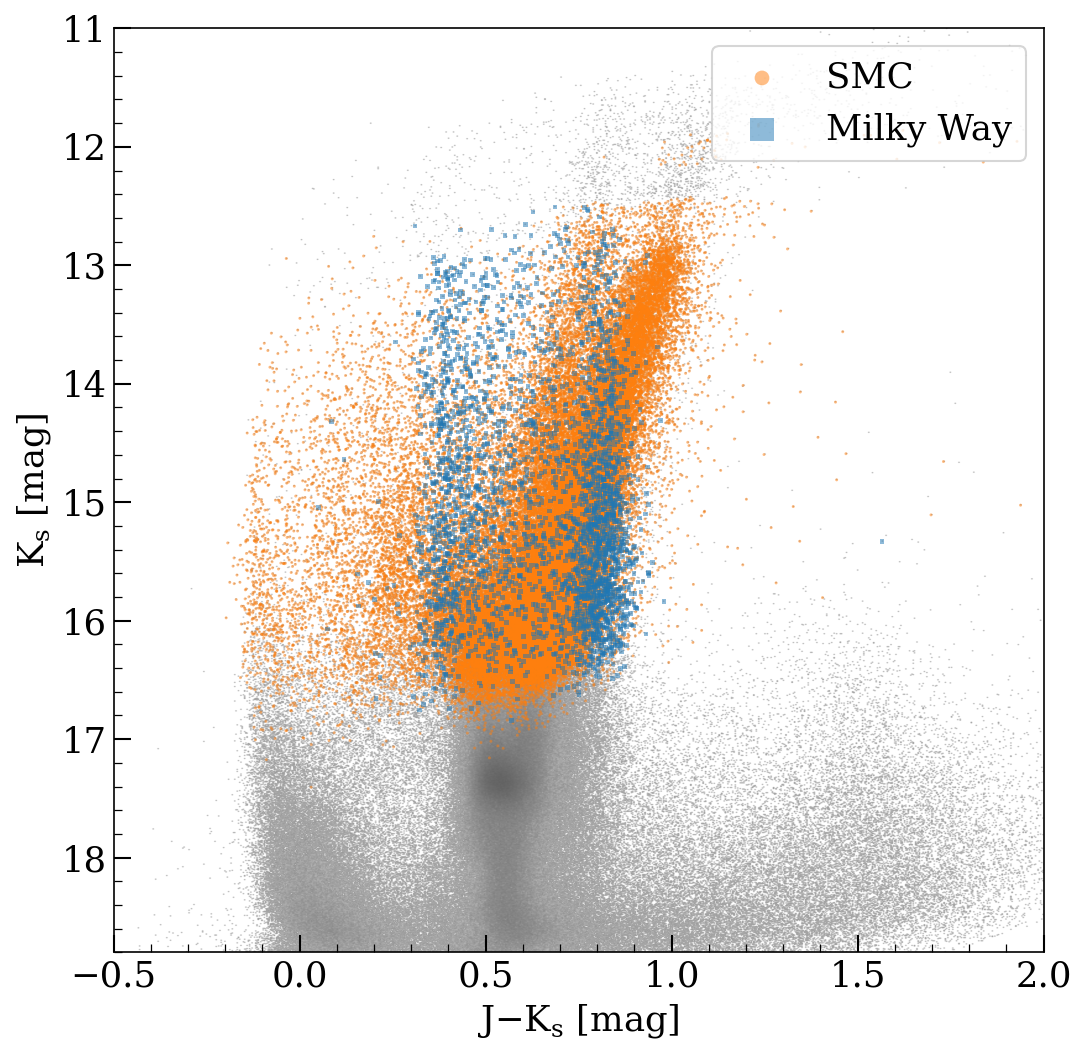}\\

\end{tabular}
\caption{Top: Vector-point diagram of all stars with measured PMs within the SMC tile (grey points). The stars that have been selected from the high-quality sample as likely SMC stars, based on their PMs, are coloured in orange, while likely foreground stars are shown as blue square symbols. Bottom: $K_s$ vs $J-K_s$ CMD of the same sources. 
\label{fig:smc_pm}
}

\end{figure}

To select only stars with the most reliable measurements for the determination of the velocity dispersion, we applied the following quality selections to the SMC PMs catalogue: we retained only sources for which (i) the PM error is smaller than the 90th percentile at any $K_s$ magnitude, (ii) the error on the PMs in both components is smaller than 0.1~mas\,yr$^{-1}$, (iii) the time baseline for the PM determination is at least 10 years, and (iv) the number of epochs in which the star has been measured is at least 80. We refer to this list as the ``high-quality'' sample, which contains $\sim$70\,000 sources. For our further analysis, we selected from this list of well-measured stars sources that most likely are members of the SMC, based on their motions. 
For this, we first fitted a single-component Gaussian-mixture model to the bulk of stars in the vector-point diagram with  $-1.5\le \mu_{\alpha}\mathrm{cos}\delta~[~\rm mas\,\rm yr^{-1}] \le2.5$ and $-3.0\le \mu_{\delta}~[\rm mas\,\rm yr^{-1}] \le1.0$. We then selected all stars that are within 4.5$\sigma$ ($\sim$0.631~mas\,yr$^{-1}$) from the mean of the fitted Gaussian ($\mu_{\alpha}\mathrm{cos}\delta=0.655$~mas\,yr$^{-1}$, $\mu_{\delta}=-1.236$~mas\,yr$^{-1}$). This selection encompasses the bulk of stars with SMC-like motions (see top panel of Figure~\ref{fig:smc_pm}).
We treat all other stars outside this selection as Milky Way foreground stars. The bottom panel of Figure~\ref{fig:smc_pm} shows the CMD of the selected SMC and Milky Way stars. As expected, Milky Way stars mainly follow two vertical stripes in the CMD at $J-K_s$ colours of $\sim$0.4~mag and $\sim$0.8~mag \citep[see, e.g.][]{ElYoussoufi19}. Given the low density of foreground stars in the vector-point diagram, the contamination of our sample of SMC members by these stars will be negligible ($<$0.01\%).

With this clean sample of well-measured SMC stars, we first employed a simple geometric model to determine the bulk motion of the galaxy and the mean velocity dispersion in RA and Dec directions within the area covered by the VISTA tile \citep[see][for a detailed description of the model]{Niederhofer21, Vijayasree26}. In this model, the SMC is treated as a rigid body that moves freely in three dimensions. The model takes into account projection effects caused by the non-negligible extent of the SMC on the sky (which means that the 3D-velocity vectors of different parts of the SMC are seen under slightly different angles) and also the uncertainties in the PM measurements. In our case these projection effects can be up to 0.06~mas\,yr$^{-1}$. For the modelling, we kept the line-of-sight velocity of the SMC, $V_{\mathrm{sys}}$, the distance $D_0$ and the dynamical centre of the SMC ($\alpha_0$, $\delta_0$) fixed. Specifically, we assumed $V_{\mathrm{sys}}=$145.6~km\,s$^{-1}$ \citep{Harris06} and  $D_0$=62.1~kpc \citep{Graczyk20}. For the centre of the SMC, we chose the optical centre \citep[$\alpha_0=13\fdg05$, $\delta_0=-72\fdg83$;][]{deVaucouleurs72}. To infer the best-fitting astrometric parameters (the bulk motion of the SMC in the western and northern directions, $\mu_{\mathrm{W,0}}$ and $\mu_{\mathrm{N,0}}$, and the mean velocity dispersion in the western and northern directions, $\sigma_{\mathrm{W}}$ and $\sigma_{\mathrm{N}}$), we employed a maximum-likelihood approach and used again the MCMC sampler \texttt{emcee} to explore the posterior probability distribution. We set up an ensemble of 32 walkers and ran the MCMC for a total of 5000 steps. We found for the bulk motion of the SMC: 
\begin{equation*}
    \begin{aligned}
    & \mu_{\mathrm{W,0}} = -0.665\pm0.001\pm0.026~\mathrm{mas}\,\mathrm{yr}^{-1}, \\& \mu_{\mathrm{N,0}} = -1.232\pm0.001\pm0.026~\mathrm{mas}\,\mathrm{yr}^{-1}.
    \end{aligned}
\end{equation*}
Here, the two uncertainties quoted for each value correspond
to the error statistical uncertainty associated to posterior probability distribution and the systematic uncertainty of the \textit{Gaia} DR3 PMs \citep{Vasiliev21}.
These values are in general agreement with the range of measurements in the recent literature \citep[e.g.][]{Zivick18, Gaia21, Dhanush25, Nakano25b, Vijayasree26}, with our result for $\mu_{\mathrm{W,0}}$ being slightly smaller (see table 2 and figure 8 by \citealt{Dhanush25} for an overview of recent measurements of the SMC bulk motion).

For the mean velocity dispersions in the western and northern directions of stars within the central $\sim$1.5~deg$^2$ of the SMC, we found values of $\sigma_{\mathrm{W}} = 112.7\pm0.4~\mu$mas\,yr$^{-1}$  and $\sigma_{\mathrm{N}} = 93.0\pm0.4~\mu$as\,yr$^{-1}$. 
These values correspond to $33.2\pm0.1$~km\,s$^{-1}$ for the dispersion in the western direction and $27.4\pm0.1$~km\,s$^{-1}$ for the dispersion in the northern direction. Since the SMC is heavily distorted along the East--West direction by the tidal forces of the LMC \citep[e.g.][]{Zivick18, Niederhofer21}, this anisotropy with a larger velocity dispersion along the direction of the tidal stretching likely reflects the disturbed nature of the velocity field. To put our derived values into context, we compare them with what has been measured in the literature. \citet{Evans08} measured the line-of-sight velocities of a sample of $\sim$2000 young OBA-type stars, finding a velocity dispersion of 30~km\,s$^{-1}$ for them. Later, \citet{Dobbie14} studied the line-of-sight velocity field of red-giant branch (RGB) stars across the SMC. For the older, metal-poor stars in their sample, they found a velocity dispersion of $26.1\pm1.0$~km\,s$^{-1}$, whereas the younger, more metal-rich subsample seems to have a smaller dispersion of $22.3\pm0.6$~km\,s$^{-1}$. Our measurements suggest dispersions within the plane of the sky that are comparable to, though slightly larger than, the values along the line-of-sight. Modelling the stellar velocity field of the SMC in three dimensions, \citet{Zivick21} found a weak rotational signal of $\sim$10--20~km\,s$^{-1}$ at 1~kpc from the SMC centre. Given the results from \citet{Evans08} and \citet{Dobbie14}, they concluded that the older populations in the SMC are largely dispersion dominated. Our results show that also for the velocity components in the plane of the sky the kinematics of the old populations are dispersion dominated. Recently, \citet{Dhanush25} analysed \textit{Gaia} DR3 PMs within the SMC and found evidence that young main sequence stars follow a rotating, disc-supported structure with an asymptotic velocity of $\sim$50--90~km\,s$^{-1}$ (depending on the population) and a dispersion of only $\sim$11~km\,s$^{-1}$.

\begin{figure}
    \centering
    \includegraphics[width=\columnwidth]{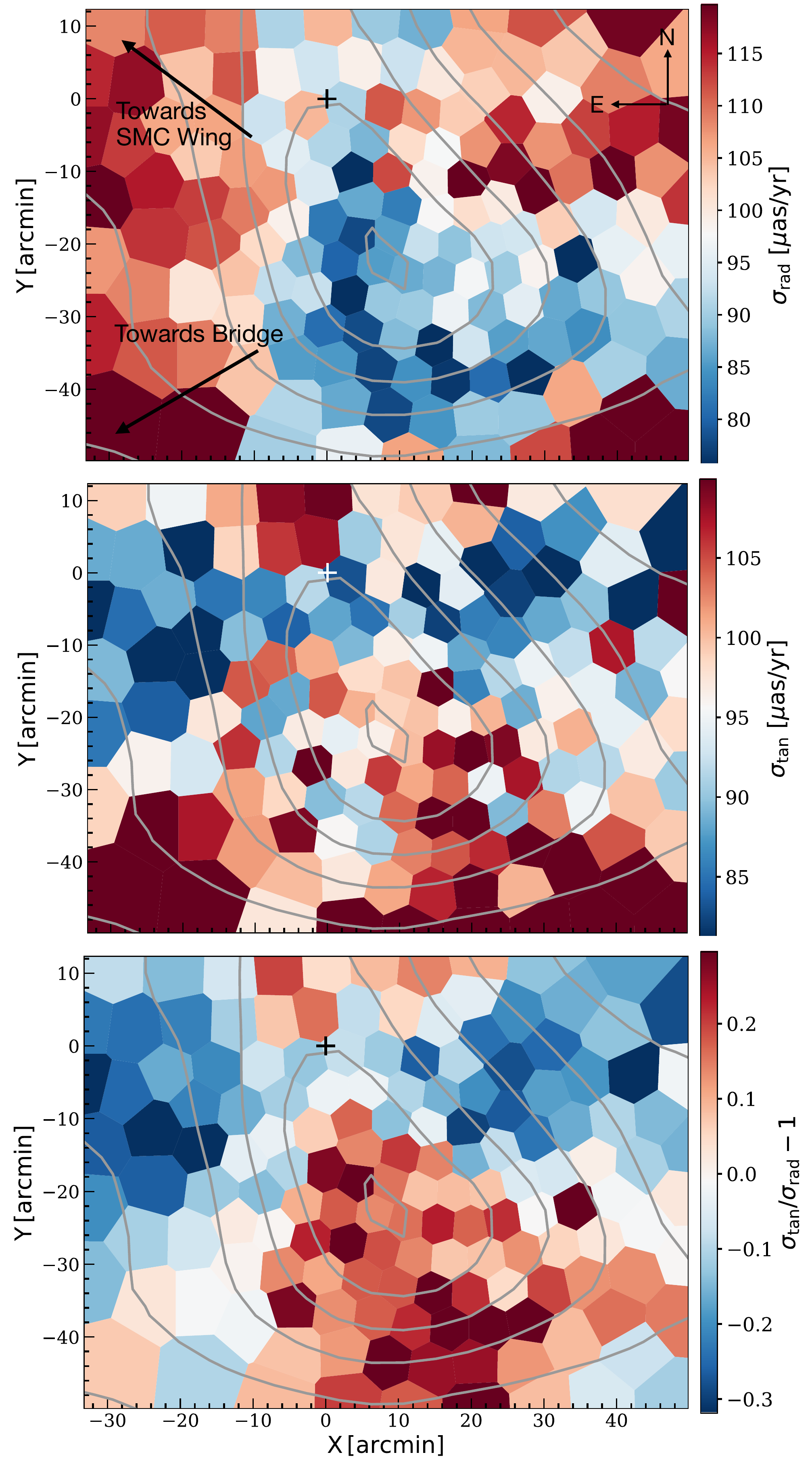}
\caption{Maps of the local velocity dispersion within the SMC. The top panel shows the radial velocity component, $\sigma_{\mathrm{rad}}$, whereas the middle panel displays the dispersion in the tangential direction, $\sigma_{\mathrm{tan}}$. The bottom panel shows the velocity dispersion anisotropy, defined as $\sigma_{\mathrm{tan}}/\sigma_{\mathrm{rad}}-1$.
Each Voronoi bin contains $\sim$400 stars. In all panels, the grey solid lines follow the contours of constant stellar density. The optical centre is marked by a cross in all panels. North is towards the top and East towards the left. The directions towards the Magellanic Bridge and the SMC Wing are indicated in the top panel. 
\label{fig:smc_vel_disp}
}
\end{figure}

We now use our high-quality catalogue to construct a spatially resolved map of the velocity dispersion in the plane of the sky to gain a better understanding of its structure. First, we subtracted from each star the contribution of the systemic motion of the galaxy at the position of the star.
Then, we converted the motions into polar coordinates, assuming the optical centre of the SMC as the dynamical centre. To be less susceptible to biases that might arise from using highly different numbers of stars for the derivation of the local dispersion, we opted to construct the map using bins with approximately equal numbers of stars. To reach this goal, we used the Voronoi tesselation code by \citet{Cappellari03}, as described by \citet{Kamann16, Kamann18}, to spatially bin the master-frame positions of the stars. For each bin, containing $\sim$400 sources (as a compromise between spatial resolution and number of stars per bin), we determined the velocity dispersion using a maximum-likelihood approach \citep[see][]{vanderMarel10} that takes into account the measurement errors of the PMs from the individual stars. We did this separately for the velocity components in the radial and tangential direction. The associated uncertainties of the determined dispersions in each bin are 4.0--5.0~$\mu$as\,yr$^{-1}$. The resulting maps of the dispersion, along with a map showing the velocity dispersion anisotropy, are displayed in Figure~\ref{fig:smc_vel_disp}. The maps show several interesting features. 
For the radial direction (top panel), stars in the East, as well as in the northwest show high velocity dispersions. In the Figures, the Magellanic Bridge, a tidal feature that connects the SMC with the LMC is located toward the southeast (as indicated in the top panel). These dynamic signatures can be interpreted by the tidal force of the LMC that disturbs the stellar kinematics in the direction of the Magellanic Bridge, the SMC Wing (located towards the northeast), as well as in the direction opposite the Bridge \citep[e.g.][]{Niederhofer18b, Zivick18, Dhanush25, Nakano25b, Vijayasree26}.
The fact that the high dispersion values reach the innermost parts of the SMC, suggests that even the densest and most bound regions of the galaxy are affected. In the map of the tangential dispersion (middle panel in Figure~\ref{fig:smc_vel_disp}), we can see high values towards the North and the South of the centre. These features are caused by the same tidal effects, as in these areas the disturbing force acts in the tangential direction. Again, these signatures are evident even in the innermost regions of the SMC.

Additionally, stars in the southeastern region show the hightest dispersion values in the tangential, as well as in the radial directions (the anisotropy map shows values close to zero in this region), indicating that the stars in this area are characterised by mainly random and chaotic motions. Indeed, \citet{Vijayasree26} showed that stars in this region display very small mean motion. Also evident from the maps is a feature towards the southwestern edge of the tile with high velocity dispersions in both components, which also stand out in the dispersion anisotropy map. \citet{Dhanush25} identified in their maps of residual motions regions with velocities that deviate from their surroundings. The area of high velocity dispersions identified here would be spatially consistent with the feature called ``western anomaly'' by \citet{Dhanush25}. They identified this feature in their sample of young main-sequence stars, but it can also be seen in their maps of RGB and red-clump stars. \citet{Dhanush25} showed that the young stars within the anomaly also have a higher scatter in the velocity along the RA direction, but not in the Dec direction and suggested that this feature is of tidal origin. Our maps provide evidence that also older stars (since our sample is dominated by RGB stars) in this region are characterised by higher dispersions, but in contrast to the young stars, we see higher levels of random motions in both velocity components. 
In conclusion, our maps portrait the disequilibrium state of the galaxy, expressed by the highly anisotropic velocity dispersions. They demonstrate that the disturbing forces by the LMC--SMC encounter not only resulted in streaming motions away from the SMC, but also in enhanced chaotic motions within the galaxy.

\subsection{PM of the LMC star cluster NGC~1916 \label{sec:ngc1916_pm}}

\begin{figure*}
\begin{tabular}{ccc}
\includegraphics[width=0.31\textwidth]{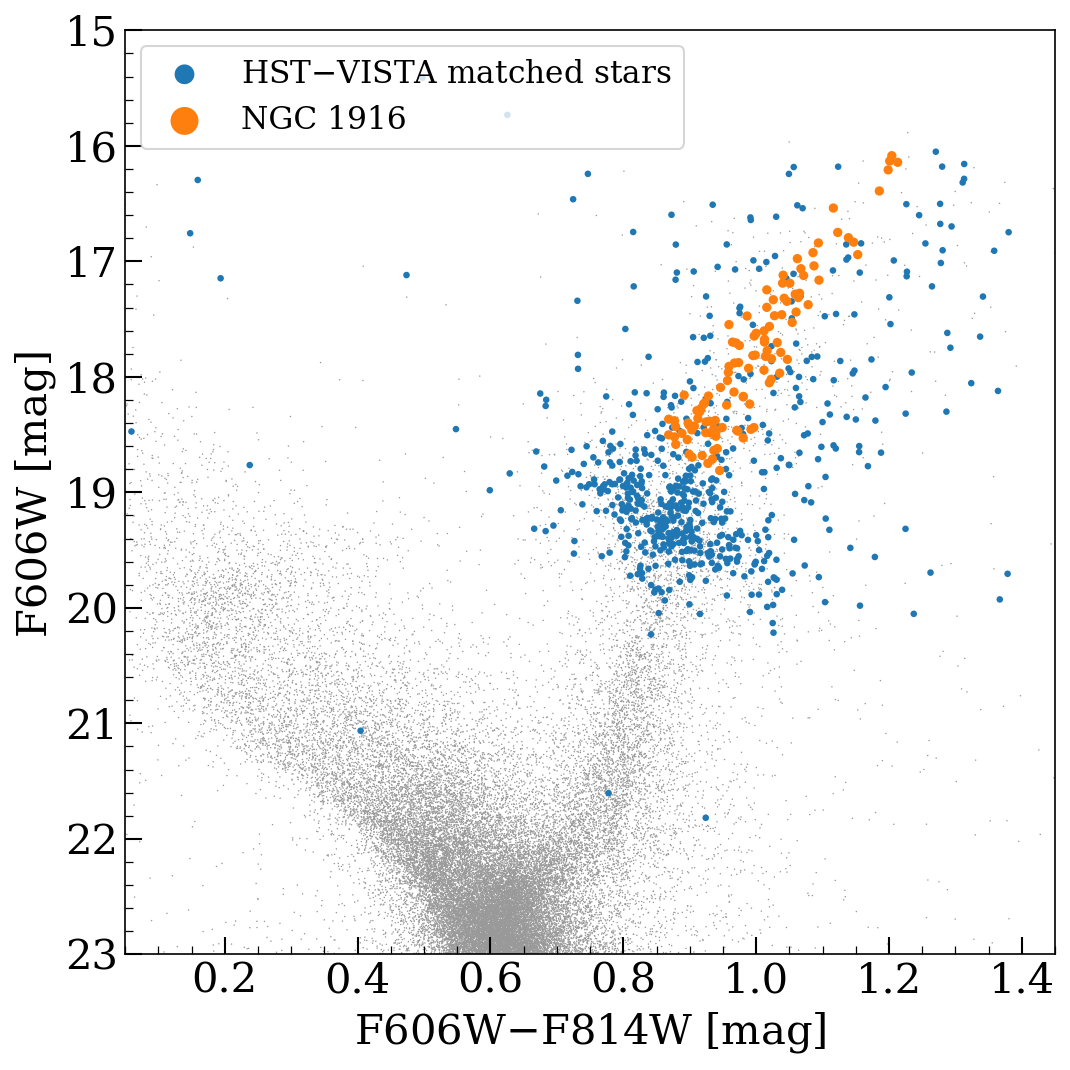} &
\includegraphics[width=0.31\textwidth]{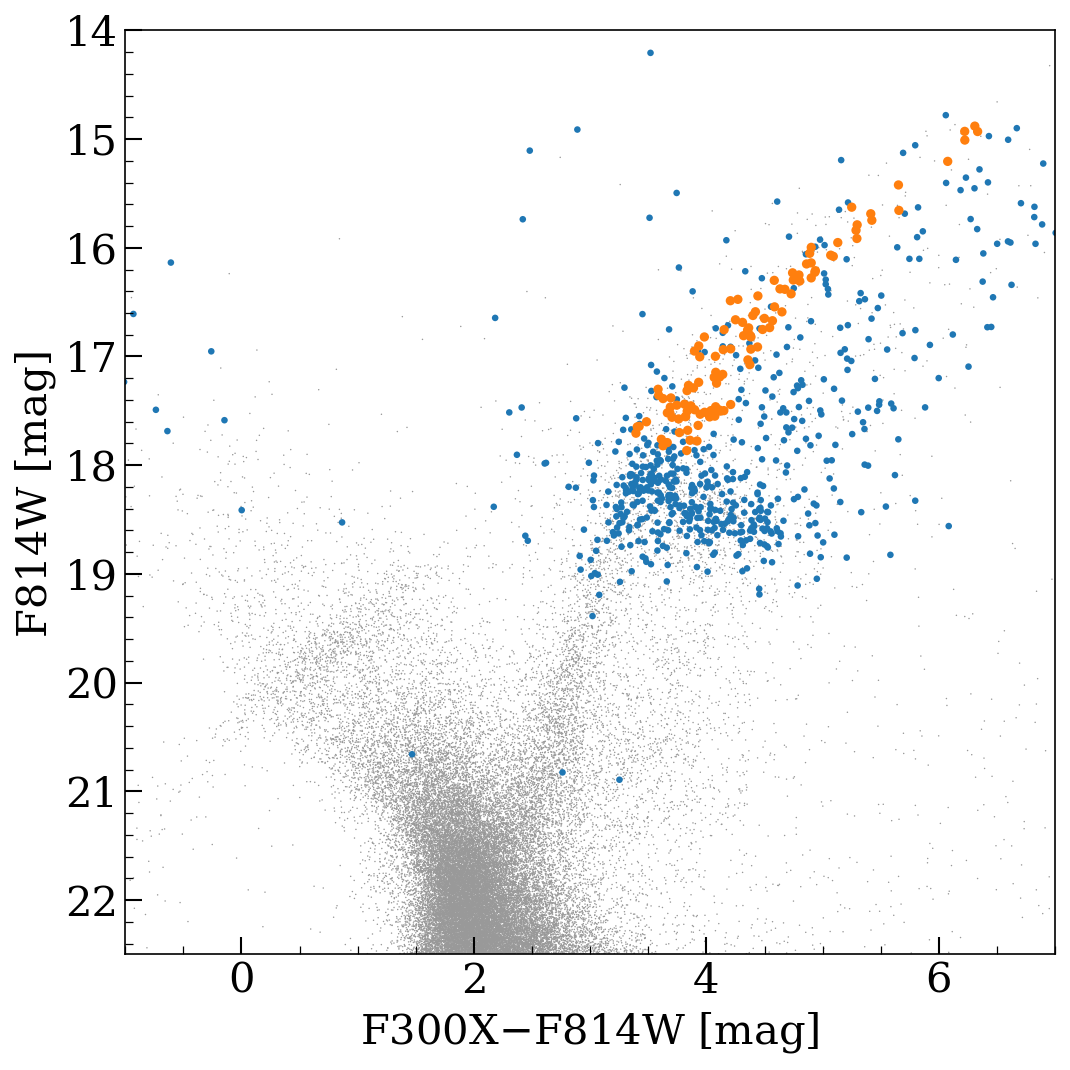} &
\includegraphics[width=0.32\textwidth]{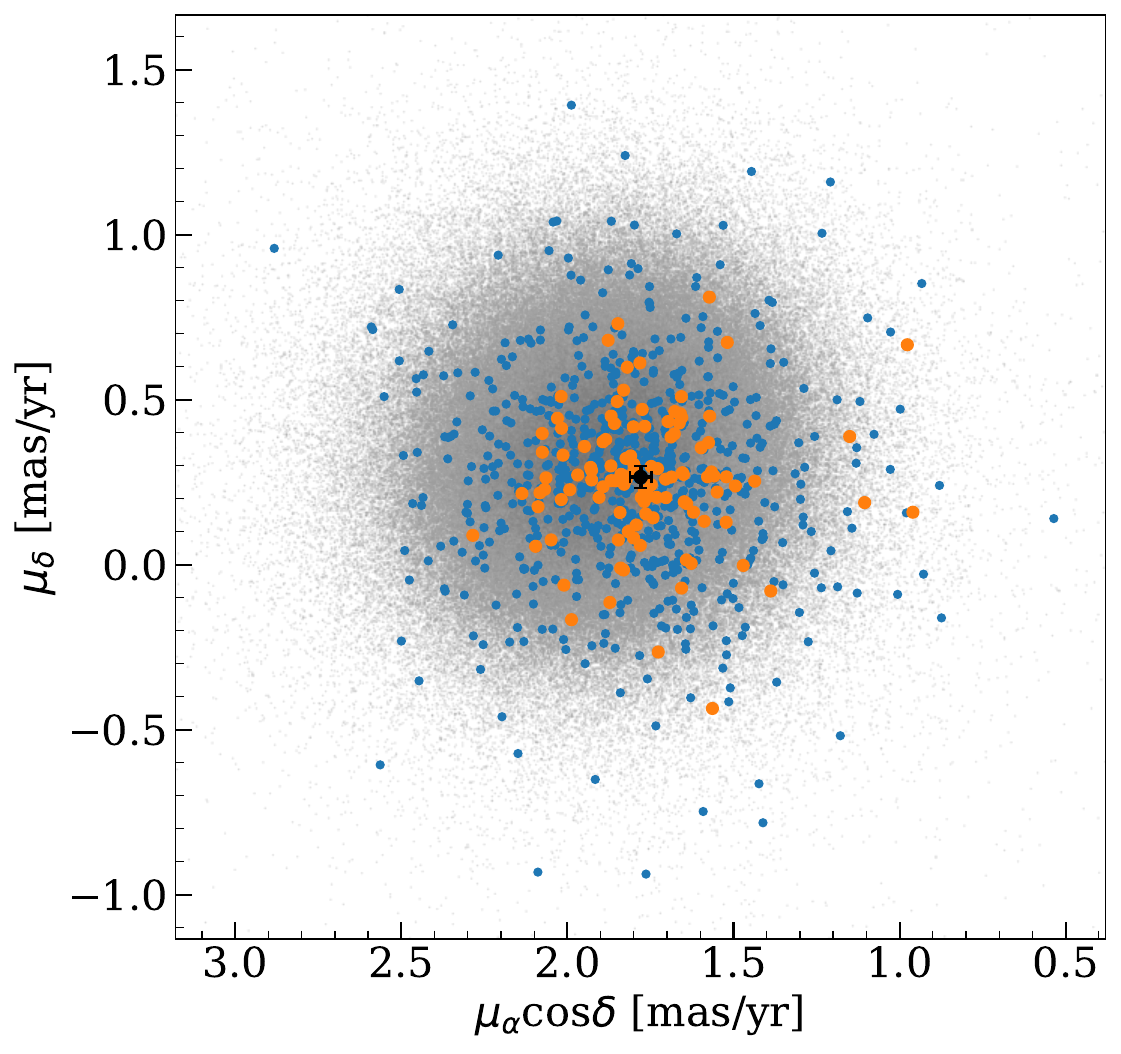} \\

\end{tabular}
\caption{Left and middle panels: m$_{\mathrm{F606W}}$ vs m$_{\mathrm{F606W}}-$m$_{\mathrm{F814W}}$ and m$_{\mathrm{F814W}}$ vs m$_{\mathrm{F300X}}-$m$_{\mathrm{F814W}}$ CMDs of all stars within $\sim$1\farcm2 from the centre of NGC~1916 (grey points). Stars in common between the HST and the VISTA catalogues are coloured in blue, whereas the stars selected as likely members of the cluster, based on their colours and magnitudes as shown in orange. Right panel: Vector-point diagram of stars in the same region. The measured bulk motion of NGC~1916 is indicated by the black point with errorbars.  
\label{fig:ngc1916_pm}
}

\end{figure*}

As a second demonstration case, we used our catalogues to determine the PM of the LMC star cluster NGC~1916. This star cluster is located in the western part of the LMC bar, in close vicinity to the variety of inferred dynamical centres \citep[see, e.g.][for an overview]{Niederhofer22}. We start by selecting stars that are likely member stars of NGC~1916, based on their CMD positions. For this, we opt to use the photometric information from HST observations. We chose HST data as they provide higher photometric precisions in the dense stellar region around the cluster, compared to the VISTA data, thanks to HST's superior resolution. NGC~1916 was observed in 2021 with the WFC3/UVIS instrument onboard HST in the F300X, F606W and F814W filters as part of programme GO-16361 (PI Ferraro). We use the photometric catalogues presented by \citet{Balakina26}, which have been created using \texttt{Dolphot} \citep{Dolphin16}.
Since the cluster is heavily affected by interstellar extinction, we corrected the photometry for differential reddening using the techniques described in detail in \citet{Bellini17b}, \citet{Milone23a}, and  \citet{Niederhofer25}. From our VISTA astrometric catalogue of LMC stars, we again selected a sample of stars with well-measured PMs. We applied the same selection criteria as described in Section~\ref{sec:smc_vel_disp}, with the only difference of using this time a threshold in PM uncertainty of 0.3~mas\,yr$^{-1}$, to have a larger sample of stars (due to the high crowing in the field of the cluster, the stellar positions can be measured less reliably, which affects the quality of the PMs). We then selected from this sample all stars that are located within $\sim$1\farcm2 from the centre of NGC~1916. Figure~\ref{fig:ngc1916_vmc_cmd} illustrates the selected stars within the VISTA $K_s$ vs $J-K_s$ CMD. 
Subsequently, we cross-identified them in the HST catalogue (blue points in all panels in Figure~\ref{fig:ngc1916_pm}). 
For this, we first cross-identified a sample of bright stars in both catalogues as reference objects to determine an initial estimate of a general six parameter transformation from the HST to the VISTA catalogue. Then, we improved the transformations by iteratively applying a 3$\sigma$-clipping to the transformation residuals of the reference stars. Finally, we applied the resulting transformation to all stars in the HST catalogue and cross-matched the two star lists with a matching radius of 0.5 master-frame pixels. 
In total, we identified 710 stars that are present in both datasets. Using the cross-matched catalogue, we constructed two CMDs, m$_{\mathrm{F606W}}$ vs m$_{\mathrm{F606W}}-$m$_{\mathrm{F814W}}$, and m$_{\mathrm{F814W}}$ vs m$_{\mathrm{F300XW}}-$m$_{\mathrm{F814W}}$, and selected by eye stars that follow the RGB of the cluster. We opted to select only stars in the upper part of the RGB, since the red clump feature of the LMC field stars intersects with the cluster RGB (at m$_{\mathrm{F606W}}\sim$19~mag). We only kept those stars that are compatible with the cluster sequence in both CMDs, leaving us with a sample of $\sim$105 likely cluster members with good PM measurements. To determine the bulk motion of the cluster, we employed a maximum-likelihood approach with an iterative sigma clipping, excluding within each iteration all stars that deviate more than three times the standard deviation from the cluster motion. For the motion of NGC~1916 we obtained as a final result: 
\begin{equation*}
    \begin{aligned}
    & \mu_{\mathrm{W}} = -1.779\pm0.032~\mathrm{mas}\,\mathrm{yr}^{-1}, & \mu_{\mathrm{N}} = 0.266\pm0.034~\mathrm{mas}\,\mathrm{yr}^{-1}.
    \end{aligned}
\end{equation*}
The quoted errors account for the statistical uncertainty and the systematic error associated to the \textit{Gaia} DR3 frame. 
\citet{Piatti19} measured the PM of NGC~1916 using data from the \textit{Gaia} DR2 catalogue \citep{Gaia18b}. Using a sample of 27 stars, they found $-$1.828$\pm$0.055~mas\,yr$^{-1}$ and 0.494$\pm$0.083~mas\,yr$^{-1}$ for the motions of the cluster in western and northern directions, respectively. Our value agrees with the one from \citet{Piatti19} within the uncertainties only in the western direction, but is smaller by about $2.5\sigma$ in the northern direction. 

We also note that the motion of NGC~1916, as measured by us, is smaller than most of the different determinations of the centre-of-mass motion of the LMC \citep[see, e.g.][and references therein]{Niederhofer22}, suggesting that the cluster is moving with respect to the dynamical centre of the galaxy. To evaluate the velocity of the cluster within the LMC, we combined our measurements with the line-of-sight velocity of the cluster (271.5$\pm$1.5~km\,s$^{-1}$, taken from the database of Structural Parameters of Local Group Star Clusters \footnote{\href{https://people.smp.uq.edu.au/HolgerBaumgardt/globular/lgclusters/parameter.html}{Structural Parameters of Local Group Star Clusters}}; \citealt{Baumgardt23}) and transformed it into the reference frame of the LMC, adopting the mathematical framework as described by \citet{vanderMarel01b} and \citet{vanderMarel02}. For the projection into the coordinate system of the LMC, we assumed for the position of the dynamical centre, the on-sky motion, as well as the orientation of the LMC disc plane, the values determined by \citet{Vijayasree25}. Additionally, we adopt a line-of-sight velocity of the LMC of 262.2~km\,s$^{-1}$ \citep{vanderMarel02}, and a distance of 49.59~kpc \citep{Pietrzynski19}. Assuming that the cluster is located within the disc plane, we found for its velocity components in cylindrical coordinates: 

\begin{equation*}
    \begin{aligned}
        & v_r = 23.88 \pm 6.68~\mathrm{km\,s}^{-1}, v_{\phi} = -0.18 \pm 7.79~\mathrm{km\,s}^{-1} \\
         & v_z = 1.82 \pm 4.45~\mathrm{km\,s}^{-1}.
    \end{aligned}
\end{equation*}
We can see that the motion of the cluster is mainly in the radial direction, away from the centre. The velocity components in the tangential direction and perpendicular to the disc plane are both consistent with zero. 
The exact values for the velocity components, however, depend on the adopted parameters for the LMC. We verified that other choices for the position of the dynamical centre \citep[from e.g.][]{Gaia21, Niederhofer21, Kacharov24}, give overall consistent results. The situation is different when adopting the values for the LMC as measured by \citet{vanderMarel14}. 
In this case, the dynamical centre of the LMC is located South of NGC~1916, only 0.18~kpc away and the cluster shows a high rotational velocity about the centre of the LMC of $v_{\phi}$=29.54$\pm$6.78~km\,s$^{-1}$. This velocity is in excess of what is expected from theoretical circular velocities at the position of the cluster, based on model potentials of the LMC \citep[e.g.][]{Kacharov24}. The other two velocity components are small or consistent with zero ($v_r$= 6.36$\pm$7.77~km\,s$^{-1}$, $v_z$ = 4.03$\pm$4.57~km\,s$^{-1}$). 

These numbers can be compared to the results by \citet{Piatti19} who also transformed their measurements of the motion of NGC~1916 into the LMC reference frame, adopting the values from \citet{vanderMarel14} for the orientation and velocity of the LMC. For the vertical and tangential velocity components they obtained $v_z = -2.0\pm6.5$~km\,s$^{-1}$ and $v_{\phi} = 61.5\pm44.5$~km\,s$^{-1}$, respectively. These results would be consistent with the ones from our work, however, the large uncertainty associated with the tangential component renders a comparison difficult. For the velocity in the radial direction, the study by \citet{Piatti19} does not list any number.

\begin{figure}
\begin{tabular}{c}
\includegraphics[width=0.48\textwidth]{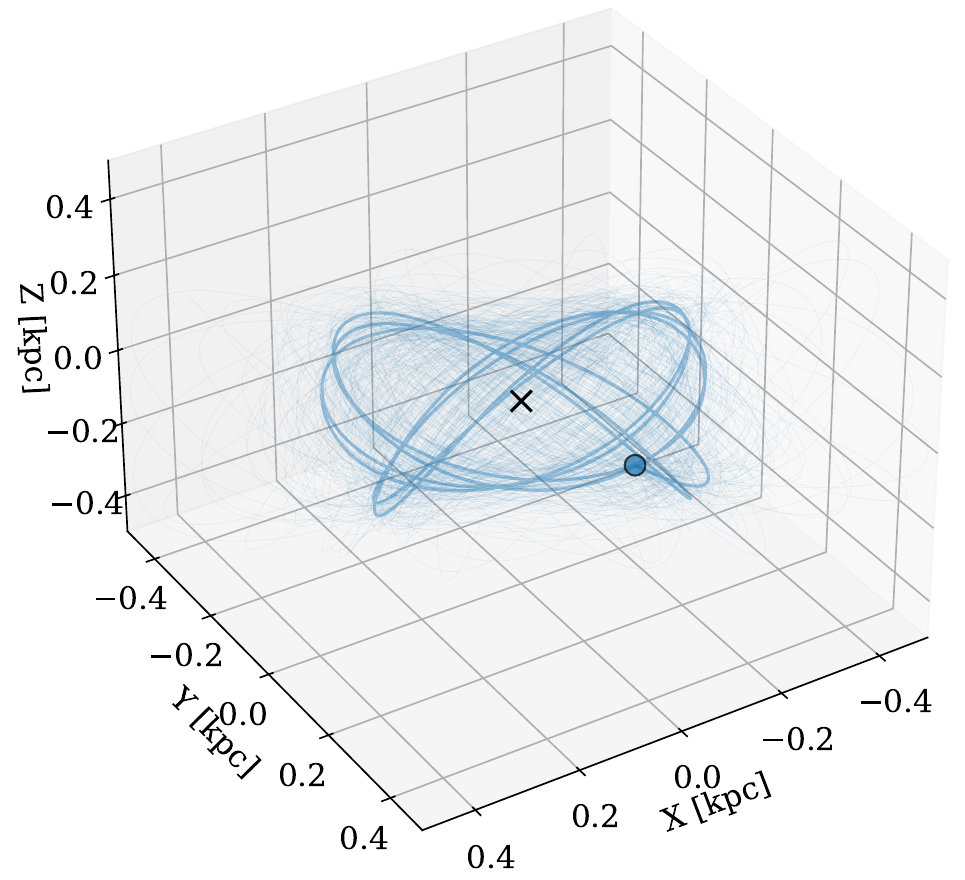} \\
\includegraphics[width=0.48\textwidth]{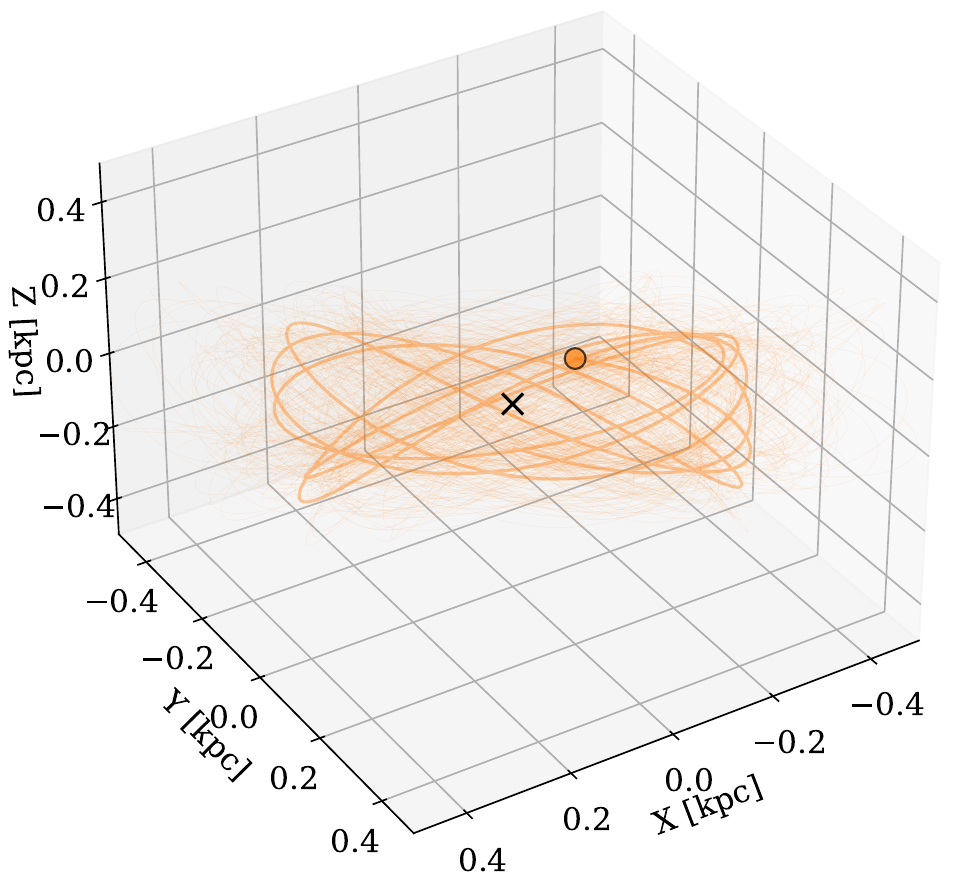} \\

\end{tabular}
\caption{Reconstructed orbit of NGC~1916 within the LMC. The top panel shows the resulting orbit assuming the parameters of the LMC as determined by \citet{Vijayasree25}, whereas the bottom panel illustrates the reconstructed orbit assuming the parameters from \citet{vanderMarel14}. The orbit has been integrated forward for 500~Myr. The coloured circle in both panels represents the current position of NGC~1916 within the LMC and the black cross indicates the assumed centre of the galaxy. The plots are oriented such that North is approximately to the top and East approximately to the left. 
\label{fig:ngc1916_orbit}
}

\end{figure}

\begin{table}
\centering
\caption{Parameters of the LMC  used for the orbit reconstruction of NGC~1916. \label{tab:LMC_params}}
\begin{tabular} {l r r}
\hline\hline
\noalign{\smallskip}
Parameter &V25 & vdM\&K14
                    \\
\noalign{\smallskip}
\hline
\noalign{\smallskip}
$\alpha_0$ [deg] & 80.30& 79.88\\
$\delta_0$ [deg] & $-$69.27& $-$69.59\\
V$_{\rm LOS, 0}$ [km\,s$^{-1}$] & 262.2\tablefootmark{a}& 261.1\\
$\mu_{\mathrm{W}, 0}$ [mas\,yr$^{-1}$] & $-$1.854& $-$1.895\\
$\mu_{\mathrm{N},0}$ [mas\,yr$^{-1}$] & 0.330& 0.287\\
D$_0$ [kpc] & 49.5\tablefootmark{b}& 50.1\tablefootmark{c}\\
$i$ [deg] & 32.8& 34.0\\
$\Theta$ [deg] & 134.5 & 139.1\\
\noalign{\smallskip}
\hline
\end{tabular}
\tablefoot{The two different parameter set are from from \citet[][V25]{Vijayasree25} and \citet[][vdM\&K14]{vanderMarel14}. The table list the coordinates of the dynamical centre ($\alpha_0$, $\delta_0$), the velocity along the line-of-sight direction V$_{\rm LOS, 0}$, the bulk motion ($\mu_{\mathrm{W}, 0}$, $\mu_{\mathrm{N},0}$), the distance D$_0$, the inclination angle of the disc ($i$), as well as the position angle of the line-of-nodes ($\Theta$). \tablefoottext{a}{\citet{vanderMarel02}}
\tablefoottext{b}{\citet{Pietrzynski19}}
\tablefoottext{c}{\citet{Freedman01}}
}

\end{table}

To get a better understanding of the motion of NGC~1916, we reconstructed its orbit within the galaxy, using the values for its position and velocity derived above. For the potential of the LMC, we assumed the model by \citet{Kacharov24}, which consists of a spherical \citet*[][NFW]{Navarro97} dark-matter halo, as well as a stellar disc and triaxial bar. 
\citet{Kacharov24} fitted line-of-sight velocities from the \textit{Gaia} DR3 catalogue employing a Schwarzschild orbit superposition method. We used here the model that assumes a mass-to-light ratio of $M/L$ = 1.5\,M$_{\sun}$/L$_{\sun}$, a suitable value for LMC-like galaxies \citep{vanderMarel02} and a total luminosity of the LMC of $1.3\times10^9$\,L$_{\sun}$ (adopted from the NASA/IPAC Extragalactic Database, NED). The model results in a total virial mass for the LMC of $1.5\times10^{11}$\,M$_{\sun}$, consistent with recent estimates of the mass of the LMC \citep[see, e.g.][]{Vasiliev23, Watkins24}. The mass of the disc is $1.5\times10^{9}$\,M$_{\sun}$ and the mass of the bar is  $4.3\times10^{8}$\,M$_{\sun}$. We employed the \texttt{python} package \texttt{galpy}\footnote{\href{http://github.com/jobovy/galpy}{http://github.com/jobovy/galpy}} \citep{Bovy15} to trace the orbit of NGC~1916 and integrated its orbit forward for 500~Myr (without the effects of dynamical friction). We also created 1\,000 realisations of the initial conditions, by randomly drawing from Gaussian distributions centred around the derived velocities and with standard deviations equal to the uncertainties. We used this range of possible initial conditions to assess the uncertainties in the resulting orbital parameters. From the sample of random realisations we selected the mean values as our estimates for the orbital parameters and used the standard deviations of the distributions as the associated uncertainties. We performed the orbit reconstruction two times, assuming the LMC parameters from \citet{Vijayasree25}, as well as from \citet{vanderMarel14}. 
The adopted values from the two studies are listed in Table~\ref{tab:LMC_params}.
The resulting orbits are illustrated in Figure~\ref{fig:ngc1916_orbit} and the basic parameters of the orbits, such as the apocentre (r$_{\rm apo}$), the maximum hight from the LMC disc plane (Z$_{\rm max}$), the pericentre (r$_{\rm peri}$), as well as the current radial distance from the LMC centre(r$_0$), are listed in Table~\ref{tab:ngc1916_orbit}. Since NGC~1916 is located close to the centre of the LMC, its orbit is influenced by the bar structure and the cluster follows a quasi-periodic orbit. For the parameters as determined by \citet{Vijayasree25}, NGC~1916 is currently located 0.27~kpc away from the dynamical centre and it follows a ``brezel''-like orbit \citep[as described by][]{Patsis15}. Assuming the values for the LMC from \citet{vanderMarel14}, NGC~1916 is currently closer to the centre (0.18~kpc) and it follows a more elongated, box-shaped orbit \citep[as described by][]{Patsis14} that is oriented approximately parallel to the bar. 
We can further see that for both choices of the LMC reference frame, the overall properties of the orbits are very similar. In both cases, the cluster follows an almost planar orbit within the disc plane (Z$_{\rm max}\lesssim0.06$~kpc) and seems to be confined within the inner regions of the LMC, with an apocentre distance $\lesssim0.45$~kpc. The reconstructed orbits further suggest that for both assumptions of the LMC parameters, the cluster gets very close to the respective dynamical centre (r$_{\rm peri}=0.03$~kpc), possibly even crossing it. 

To this point, we assumed for the cluster the most likely configuration that it is located within the LMC disc plane. Here we now assess how placing the cluster at different distances would influence its reconstructed orbit. To do so, we created a sample of multiple distances to NGC~1916 that vary between $+2.5$~kpc and $-2.5$~kpc from its initially adopted distance and performed the orbit integration with the resulting positions and velocities. We found that for most of the realisations the current absolute vertical velocity $v_z$ is less than $\sim$10~km\,s$^{-1}$, meaning that the cluster is always close to its maximum vertical distance from the LMC disc plane. Changing the distance by less than $\sim$1.5~kpc in both directions resulted in orbits that are similar in shape to the one where the cluster is placed within the disc plane. In these cases, the cluster reaches larger in-plane distances from the LMC centre (up to $\sim$1.3~kpc) and its orbit extends further above and below the disc plane (from $\sim$0.1~kpc, up to $\sim$1.6~kpc). Changing the cluster distance by more than $\sim\pm$1.5~kpc had a larger impact on the resulting orbit. For these configurations, the orbit of NGC~1916 becomes less influenced by the LMC bar structure. This results in orbits that lie close to a plane approximately perpendicular to the disc plane and the cluster can reach maximum vertical distances from the disc of $\sim$1.6~kpc up to $\sim$2.5~kpc.

\begin{table}\small
\centering
\caption{Orbital parameters of NGC~1916 for two different choices of the LMC reference frame. \label{tab:ngc1916_orbit}}
\begin{tabular} {l r@{\,}c@{\,}l  r@{\,}c@{\,}l r@{\,}c@{\,}l c}
\hline\hline
\noalign{\smallskip}
LMC
      &  \multicolumn{3}{c}{r$_{\mathrm{apo}}$} 
        & \multicolumn{3}{c}{Z$_{\mathrm{max}}$} 
            & \multicolumn{3}{c}{r$_{\mathrm{peri}}$}
                    & r$_0$
                    \\
parameters
&   \multicolumn{3}{c}{[kpc]}
      & \multicolumn{3}{c}{[kpc]}
      & \multicolumn{3}{c}{[kpc]}
      & [kpc]
      \\
\noalign{\smallskip}
\hline
\noalign{\smallskip}
V25  &   0.40 & $\pm$ & 0.08  &   0.02 & $\pm$ &  0.02  &    0.03 & $\pm$ &   0.02  &  0.27\\ 
vdM\&K14  &    0.43 & $\pm$ & 0.11  &   0.04 & $\pm$ &  0.04  &  0.03 & $\pm$ &   0.02   & 0.18\\ 
\noalign{\smallskip}
\hline
\end{tabular}
\tablefoot{V25: \citet{Vijayasree25}; \\ vdM\&K14: \citet{vanderMarel14}}

\end{table}

%--------------------------------------------------------------------

\section{Summary and Conclusions}\label{sec:conclusions}

In this work we presented PM measurements within the central $\sim$1.5~deg$^2$ of the LMC and SMC. We combined data from the VISTA telescope taken over a time span of more than 10 years comprising 102 epochs of observations. Applying state-of-the-art photometric and astrometric reduction techniques that have been tailored to VISTA observations, we were able to achieve nominal PM precisions for the best-measured stars within both Clouds of $\sim$55~$\mu$as\,yr$^{-1}$. In total, we derived PMs for $\sim$2\,100\,000 sources within the LMC and $\sim$1\,100\,000 sources within the SMC and anchored our astrometry to the \textit{Gaia} DR3 absolute reference frame.
To demonstrate the capabilities of our PM data set, we presented two science applications. For the first one, we constructed for the first time resolved maps of the local velocity dispersion within the SMC. The maps illustrate structures in the dispersion distribution that are indicative of the tidal expansion of the SMC and show regions that are dominated by chaotic stellar motions. 
In the second science application, we combined our astrometric data set with the HST photometric catalogue of NGC~1916 to determine its bulk motion within the reference frame of the LMC. Combining this motion with its line-of-sight velocity, we reconstructed the orbit of the cluster. We found that NGC~1916 follows an almost planar, quasi-periodic orbit close to the LMC disc plane. The reconstructed orbit suggests that the cluster is confined within the inner $\sim$0.40~kpc of the galaxy, possibly also crossing the dynamical centre. 

For future studies, we will combine the PMs presented in this work with spectroscopic data from the 4MOST One Thousand and One Magellanic Fields \citep[1001MC][]{Cioni19} survey. This will allow us to investigate the chemo-dynamical structure within the innermost regions of the Clouds. The PM catalogues will be publicly released as part of this forthcoming work.

%--------------------------------------------------------------------

\begin{acknowledgements}  
We thank the anonymous referee for providing constructive comments and suggestions that improved the quality of our paper.
This research was supported by the Deutsche Forschungsgemeinschaft (DFG, German Research Foundation) - Cl 213/10-1.
ML and LRB acknowledge support by the INAF grant ``Improved Astrometric and Photometric Techniques with Space Telescopes'' (Ob.Fu. 1.05.23.05.05 -- CUP: C93C23006710005).
We thank the Cambridge Astronomy Survey Unit and the Wide Field Astronomy Unit in Edinburgh for providing calibrated data products under the support of the Science and Technology Facility Council.
This work has made use of data from the European Space Agency (ESA) mission \textit{Gaia} (\url{https://www.cosmos.esa.int/gaia}), processed by the Gaia Data Processing and Analysis Consortium (DPAC, \url{https://www.cosmos.esa.int/web/gaia/dpac/consortium}). Funding for the DPAC has been provided by national institutions, in particular the institutions participating in the Gaia Multilateral Agreement.
This research made use of \texttt{astropy},\footnote{\href{http://www.astropy.org}{http://www.astropy.org}} a community-developed core \texttt{python} package for Astronomy \citep{Astropy22}, \texttt{iphython} \citep{Perez07}, \texttt{Jupyter Notebook} \citep{Kluyver16}, \texttt{matplotlib} \citep{Hunter07}, \texttt{numpy} \citep{Harris2020} and \texttt{scipy} \citep{Virtanen20}.
\end{acknowledgements}

%\empty

%\newpage

\bibliographystyle{aa}
\bibliography{references}

%--------------------------------------------------------------------

\begin{appendix} 
\nolinenumbers

\section{Selection of stars for PM measurements}

\begin{figure}
    \centering
    \includegraphics[width=\columnwidth]{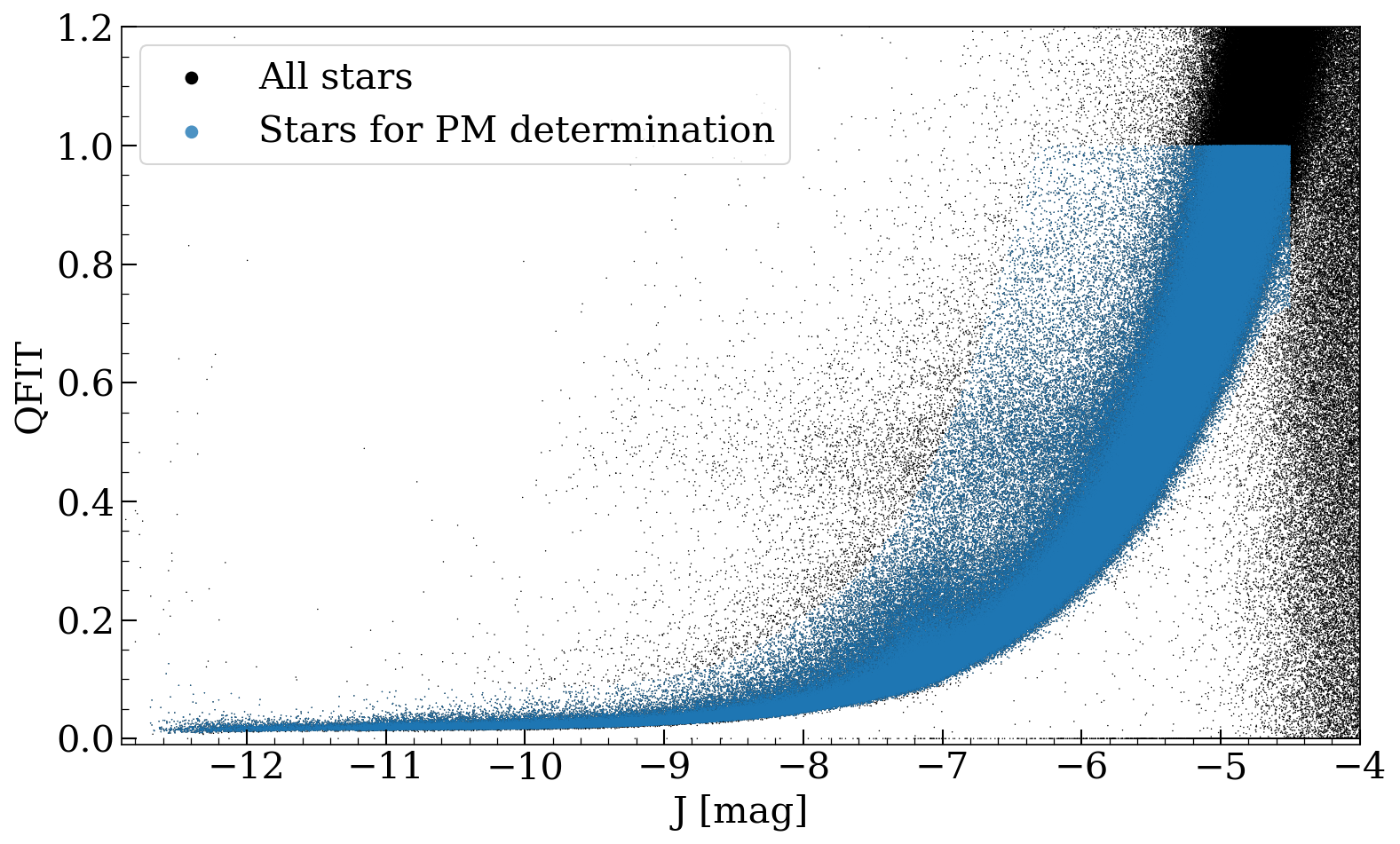}
    \caption{\texttt{QFIT} as a function of instrumental $J$-band magnitude for first-epoch observation of the SMC tile. Black points show all stars measured by \texttt{KS2}. Blue dots correspond to stars selected in this epoch for PM determinations.}
    \label{fig:pm_star_selection}
\end{figure}

Figure~\ref{fig:pm_star_selection} illustrates, using the first epoch of observations of the SMC tile in the $J$-band as an example, the distribution of the \texttt{QFIT} parameter as a function of instrumental magnitude. The black points correspond to all stars measured by \texttt{KS2}, whereas the blue dots are stars that we selected in this epoch for PM determinations.

\section{Illustration of the astro-photometric catalogues\label{app:CMDs}}

\begin{figure*}
\begin{tabular}{cc}
\includegraphics[width=0.47\textwidth]{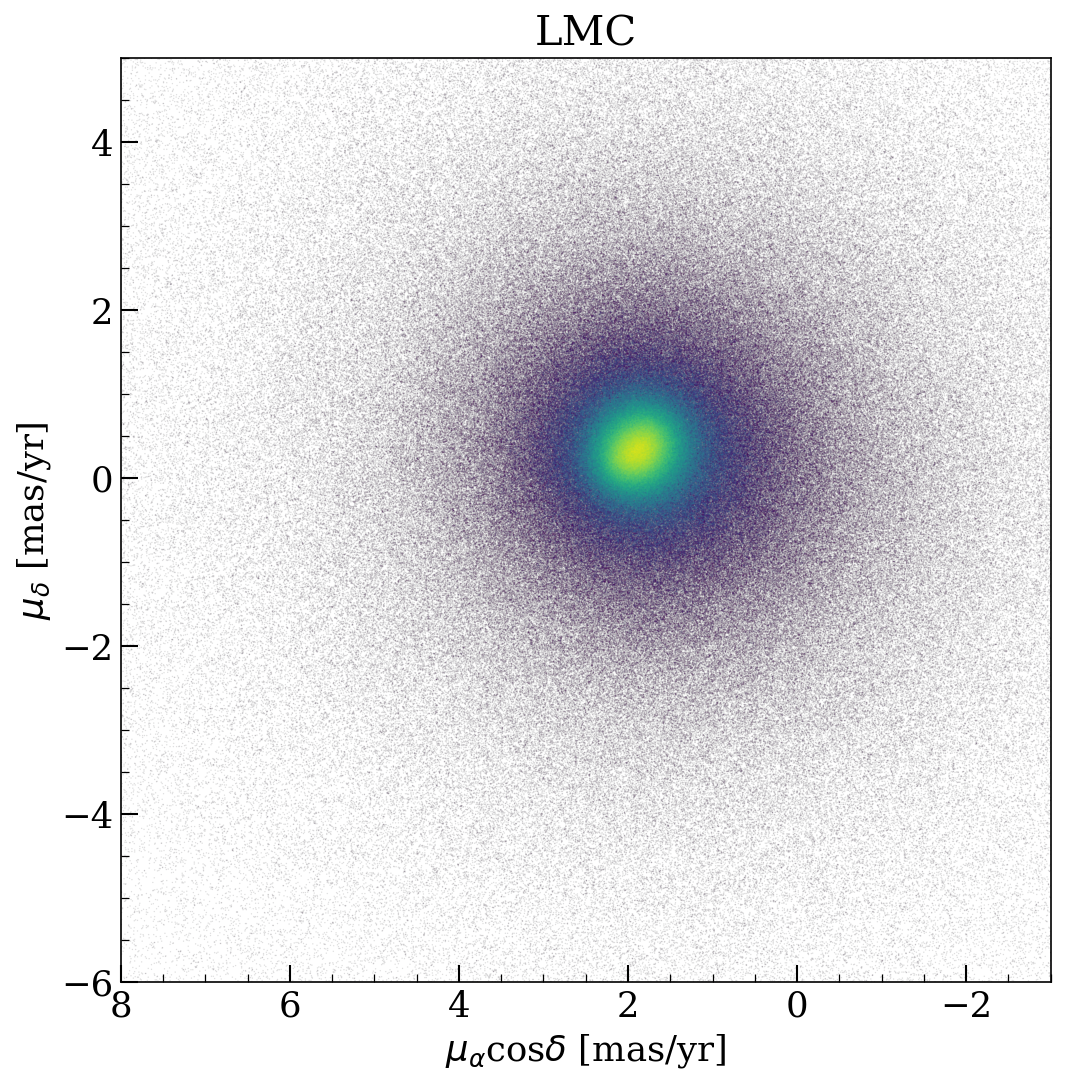} & 
\includegraphics[width=0.47\textwidth]{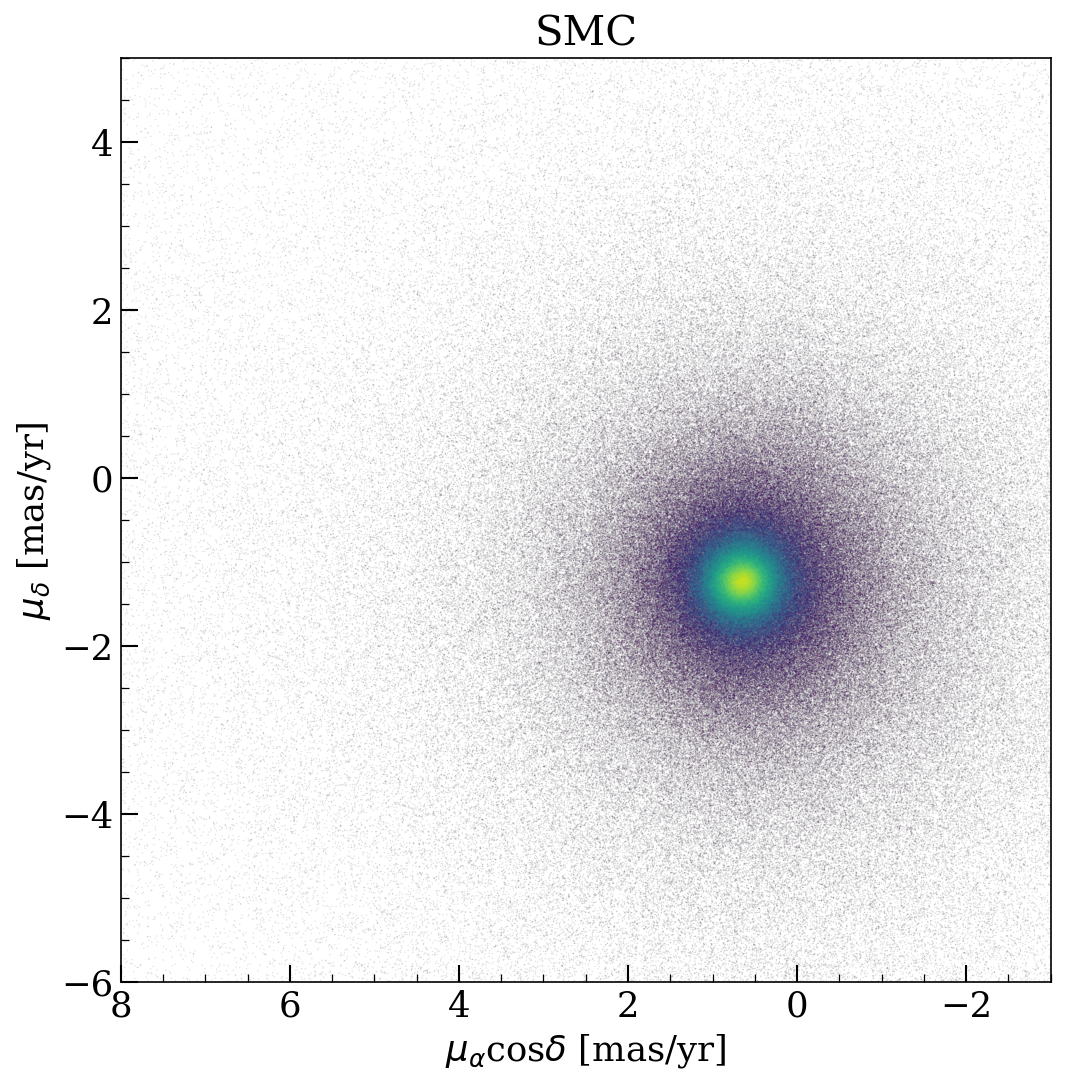} \\
\includegraphics[width=0.49\textwidth]{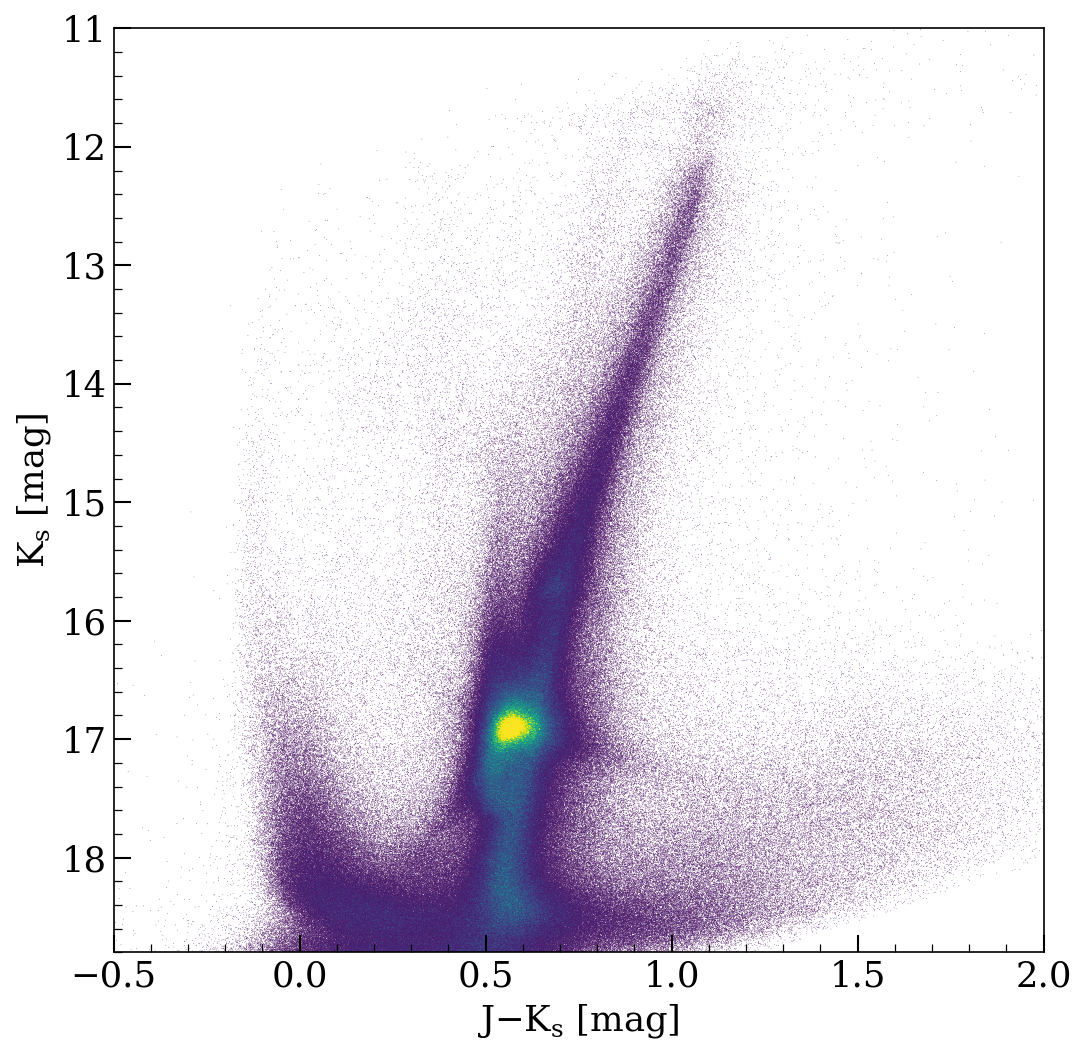} & 
\includegraphics[width=0.49\textwidth]{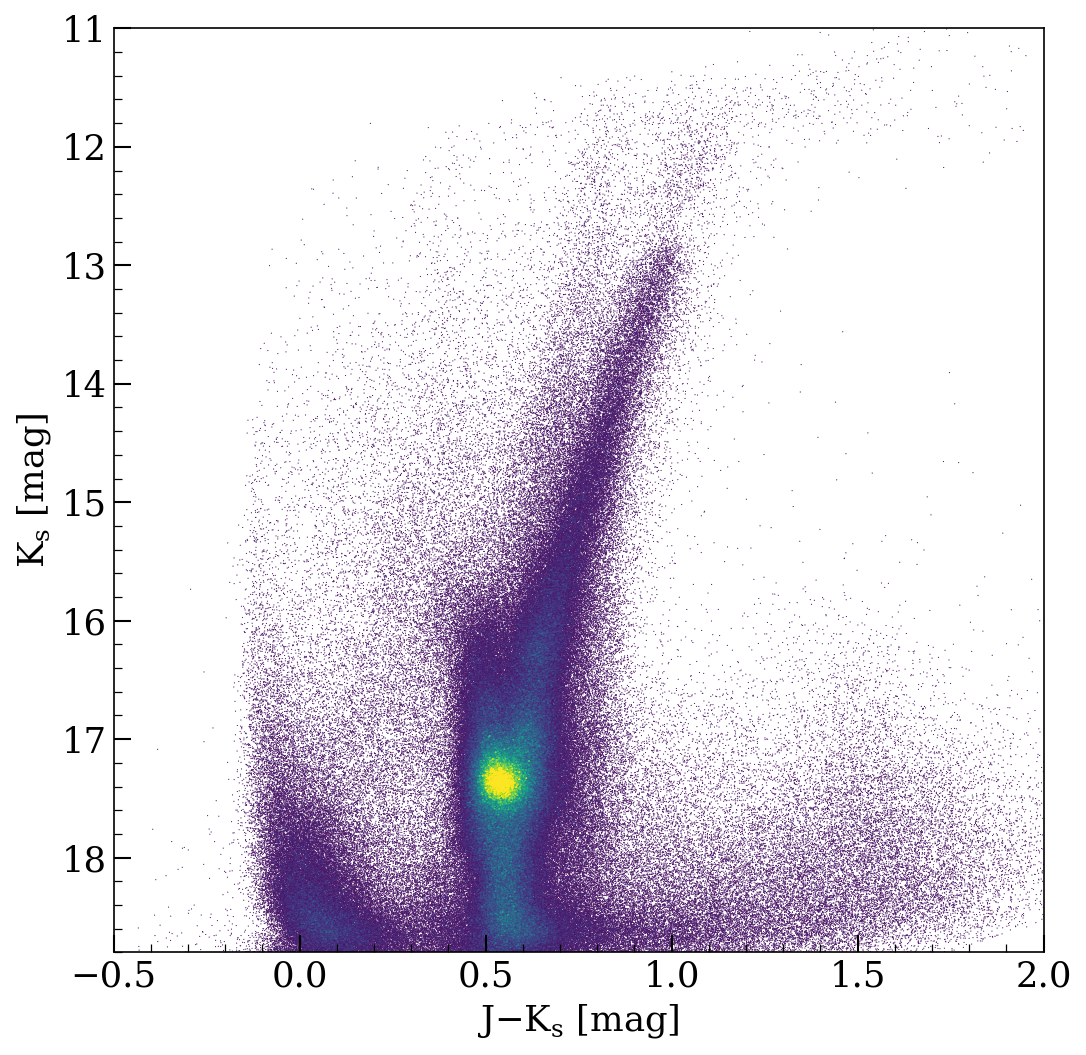} \\

\end{tabular}
\caption{Top panels: Vector-point diagrams of all stars with measured PMs within the LMC (left panel) and the SMC (right panel). Bottom panels: $K_s$ vs $J-K_s$ CMDs of the same sources. 
\label{fig:cmd_vpd}
}

\end{figure*}

To illustrate the content of our astro-photometric catalogues, Figure~\ref{fig:cmd_vpd} shows, for the LMC and the SMC, the vector-point diagrams and the CMDs of stars with measured PMs. 

\section{Uncertainty inflation factor}

\begin{figure}
    \centering
    \includegraphics[width=\columnwidth]{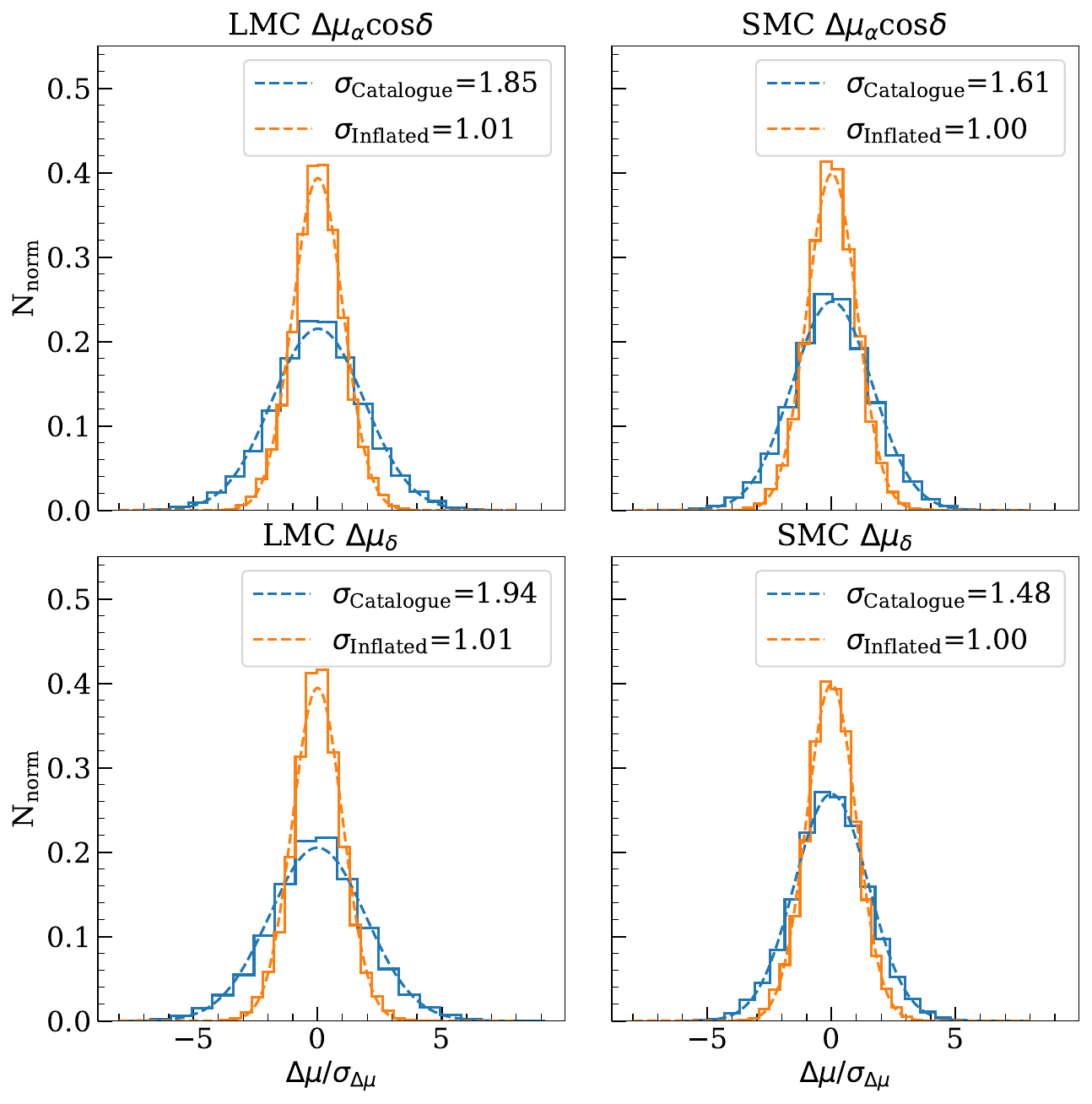}
    \caption{Distributions of the normalised PM differences between the VISTA and \textit{Gaia} DR3 catalogues. The left panels show the distributions for the LMC in $\mu_{\alpha}$cos$\delta$ (top) and in $\mu_{\delta}$ (bottom). The right panels show the same for the SMC. The blue histogram in each panel shows the distribution resulting from the original uncertainties, whereas the orange histogram shows the distribution after the inflation factor has been applied to the VISTA uncertainties. The dashed curves correspond to the Gaussian fits to the distributions. The standard deviations of the fitted Gaussians are indicated within each panel.}
    \label{fig:inflation-factor}
\end{figure}

Figure~\ref{fig:inflation-factor} illustrates the distributions of the PM differences between the VISTA and \textit{Gaia} DR3 catalogues, normalised by their combined uncertainties. In each panel, the blue curve corresponds to the distribution resulting from the original uncertainties, whereas the orange curve follows the distribution after the inflation factor has been applied to the VISTA uncertainties.

\section{VISTA CMD of stars in the field of NGC~1916}

\begin{figure}
    \centering
    \includegraphics[width=\columnwidth]{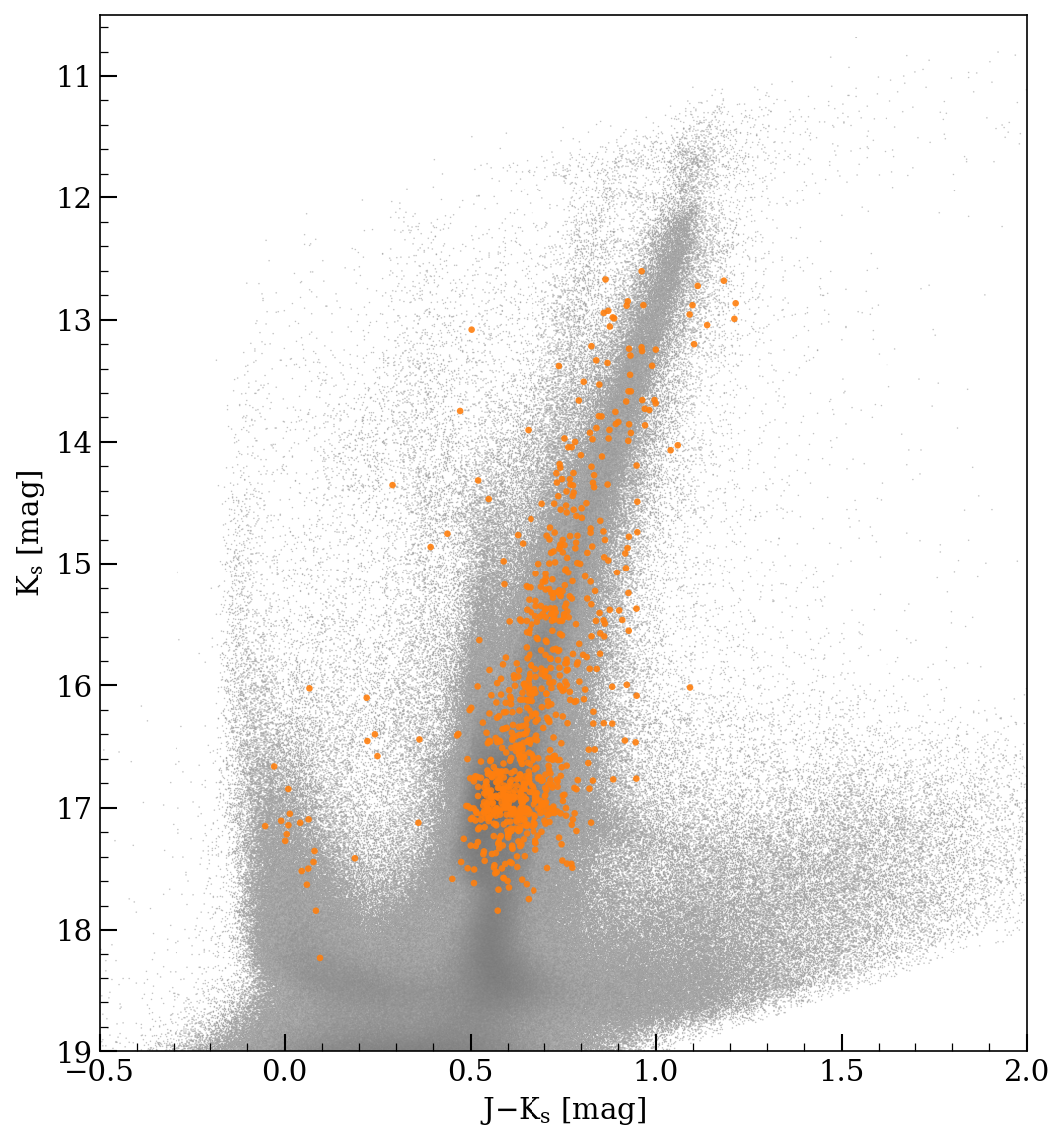}
    \caption{$K_s$ vs $J-K_s$ CMD of well-measured stars within 1\farcm2 from the centre of NGC~1916 (orange dots). The grey points in the background show all stars with the LMC tile for orientation.}
    \label{fig:ngc1916_vmc_cmd}
\end{figure}

Figure~\ref{fig:ngc1916_vmc_cmd} presents the VISTA $K_s$ vs $J-K_s$ CMD of well-measured stars within 1\farcm2 from the centre of NGC~1916. 

\end{appendix}

\end{document}